\documentclass[physrev, aps,twocolumn, amsmath, amssymb, floats, floatfix,longbibliography,english]{revtex4-2}

\DeclareMathOperator{\sign}{sign}
\DeclareUnicodeCharacter{2212}{-}
\newcommand*{\defeq}{\stackrel{\text{def}}{=}}

\usepackage{graphicx}
\usepackage{bm}
\usepackage[scr=dutchcal]{mathalpha} 

\usepackage{hyperref}
\hypersetup{
	colorlinks,
	allcolors=black}

\makeatletter

\allowdisplaybreaks

\begin{document}

	\title{Global classification and local spatial resolution of mixed-dimensional topological phases}
	\author{Harry MullineauxSanders}
	\affiliation{SUPA, School of Physics and Astronomy, University of St.~Andrews, North Haugh, St.~Andrews KY16 9SS, United Kingdom}
	\author{Bernd Braunecker}
	\affiliation{SUPA, School of Physics and Astronomy, University of St.~Andrews, North Haugh, St.~Andrews KY16 9SS, United Kingdom}

\date{\today}

\begin{abstract}
	Topological phases can emerge in states bound to low-dimensional interfaces embedded in a higher dimensional substrate. When multiple interfaces are present, hybridisation between the bound states can give rise to topological phases that cannot be characterised by treating each interface independently.
	For topologically trivial substrates, we demonstrate that the global topological classification can be obtained from a Green's function based topological Hamiltonian with a matrix structure that captures the coupling between the interfaces. We further introduce a family of spatially resolved topological Hamiltonians that reveals how the topological states spread between the interfaces. We show that zeros of the Green's function are key to determining the spatial extent of the topologically non-trivial regions, and to establish at what distances interfaces can be considered as independent. The method is illustrated for up to three one-dimensional magnetic interfaces embedded in a two-dimensional superconductor.
\end{abstract}

\maketitle


\section{Introduction}
\begin{figure}
	\centering
	\includegraphics[width=0.5\textwidth]{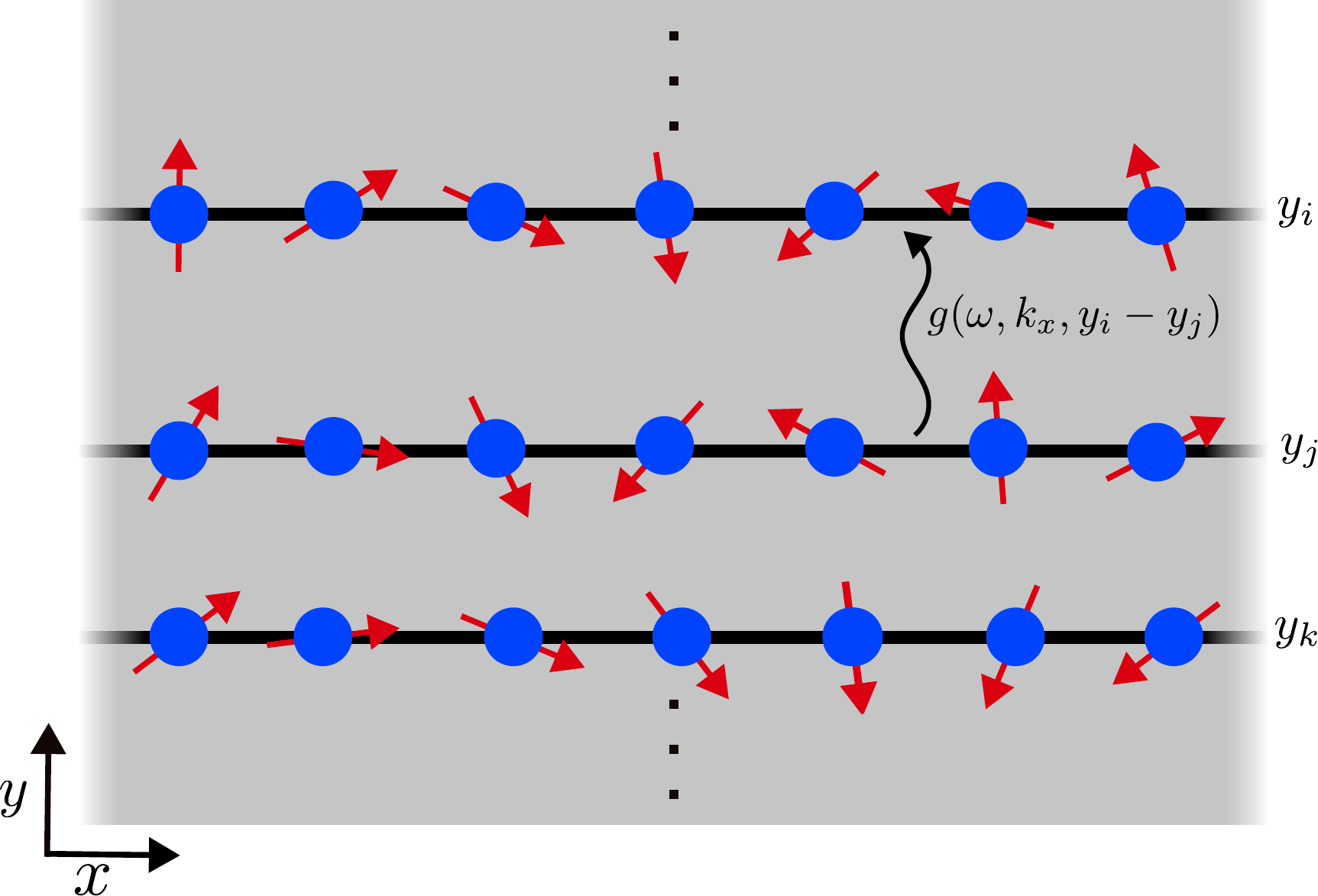}
	\caption{Example of a mixed-dimensional dimensional topological phase formed by multiple parallel interfaces of magnetic impurities placed into a superconductor. Topological phase transitions in the emerging in-gap interface states can be tuned through spiral magnetic ordering. The bound states of each interface hybridise via propagation through the substrate, the strength of which is controlled by the amplitude of the substrate's Green's function $g(\omega,k_x,y-y')$ and the scattering strengths $V_m$.}
	\label{system-schematic}
\end{figure}
Topological phases of one-dimensional (1D) systems can be engineered by placing a 1D interface into a higher dimensional insulator or superconductor \cite{nadj-perge_proposal_2013,pientka_topological_2013,tuegel_embedded_2019,velury_embedded_2022,carroll_subgap_2021,carroll_subgap_2021a,mullineauxsanders_topological_2024,neupert_shiba_2016}, as illustrated in Fig.~\ref{system-schematic}. Such systems, referred to as mixed-dimensional, may maintain translational invariance parallel to the interface, e.g.\ along the $x$ direction, but break it in the perpendicular directions $\mathbf{y}$. Depending on the symmetries of the system, scattering on the interfaces can bind quasi-1D electronic modes. These form in-gap bands that themselves can be gapped or gapless, and gap closures and re-openings may be tuned through the interface scattering \cite{wang_impurity_2004,shiba_classical_1968}. In such a way it is possible to obtain topological phase transitions within the in-gap bands.
Mixed-dimensional systems exhibiting such behaviour have been studied extensively in the context on magnetic interfaces in even parity superconductors, either with spirally ordered magnetic moments \cite{choy_majorana_2011,nadj-perge_proposal_2013,braunecker_interplay_2013,pientka_topological_2013,reis_selforganized_2014,weststrom_topological_2015,carroll_subgap_2021,carroll_subgap_2021a,mullineauxsanders_topological_2024, christensen_spiral_2016,pawlak_majorana_2019,klinovaja_topological_2013,vazifeh_selforganized_2013,schecter_spinlattice_2015} or with ferromagnetically ordered moments in superconductors with strong spin-orbit coupling like lead or rhenium \cite{poyhonen_topological_2016,li_topological_2014,brydon_topological_2015,sedlmayr_analytical_2021,nyari_topological_2023,laszloffy_topological_2023,nadj-perge_observation_2014,ruby_end_2015,ruby_exploring_2017,feldman_highresolution_2017,schneider_controlling_2020,kim_tailoring_2018,pawlak_probing_2016}. Such interfaces are intended to realise topological superconductivity analogous to the model system put forward in Ref.~\citenum{kitaev_unpaired_2001}.

As isolated magnetic impurities create in-gap bound states \cite{yuluh_bound_1965,shiba_classical_1968,rusinov_superconductivity_1969,wang_impurity_2004,balatsky_impurityinduced_2006}, interfaces created by chains of sufficiently distant magnetic scatterers can be modelled by effective 1D tight-binding models \cite{pientka_topological_2013}. By contrast, in the limit where the individual bound states have a decay length that is significantly larger than the separation between the impurities, the interface is best modelled as a continuous magnetic field \cite{carroll_subgap_2021}. This limit is realised particularly with iron impurities on the surface of three-dimensional superconductors like lead \cite{pawlak_probing_2016} and two-dimensional superconductors such as NbSe$_2$ \cite{menard_coherent_2015}. Furthermore, the spatial extent of the in-gap states makes it tricky to reduce their description to an actual 1D model. For the latter to faithfully reproduce expectation values and preserve the orthogonality of the in-gap states, the dimensional reduction is only possible if there is no entanglement between the transverse degrees of freedom $\mathbf{y}$ and any other degree of freedom such as $x$, spin, or Nambu index \cite{carroll_subgap_2021a}. For magnetic interfaces this condition is generally not observed, such that either the entire dimensionality of the substrate must be taken into account or a spatial truncation at some finite distance $\mathbf{y}$ to the interface must be introduced \cite{tuegel_embedded_2019} that, however, requires a case-by-case testing of its appropriateness \cite{mullineauxsanders_topological_2024}. An efficient alternative was proposed for a single interface through the use of an effective 1D topological Hamiltonian $H^\text{top}$ obtained from the inverse of the full Green's function with the transverse coordinates $\mathbf{y}$ pinned to the interface position \cite{carroll_subgap_2021a,sedlmayr_analytical_2021,mullineauxsanders_topological_2024}. The topological Hamiltonian had previously been proposed for studying topological phenomena in interacting systems \cite{volovik_universe_2009,wang_simplified_2012,wang_topological_2013}. This approach bypasses the need of a 1D model by focusing only on capturing the topological properties through the conventional calculation of topological invariants from $H^\text{top}$. It is exact by not introducing any truncation error, and it is either analytically trackable or numerically efficient as it only requires to resolve the degrees of freedom along the 1D interface.
For topologically trivial substrates whose local Green's function does not possess a zero on the Fermi level, this approach is proven to produce the correct topological classification of the interface states \cite{mullineauxsanders_topological_2024}. On the other hand, the existence of a local zero obstructs the construction of the topological Hamiltonian, such that many topologically non-trivial substrates cannot be assessed in this way. If the construction is possible though, the topological Hamiltonian will still capture phase transitions through gap closures of the in-gap bands but may not necessarily continuously connect with the trivial atomic limit.

Hence mixed dimensional models with a single interface have a relatively simple topological classification, requiring only the knowledge of the scattering Green's function at the transverse coordinate $\mathbf{y}$ pinned to the single point at the interface, from which then topological invariants can be calculated by conventional methods through the position or momentum dependence along the $x$ direction only.
Furthermore, by not just pinning the $\mathbf{y}$ coordinate of the Green's function to the interface position, it is possible to define a class of topological Hamiltonians $H^\text{top}(\mathbf{y})$ that is indexed by general positions $\mathbf{y}$. If the substrate is topologically trivial and $H^\text{top}(\mathbf{y})$ is topologically non-trivial when $\mathbf{y}$ is at the interface, it has been shown \cite{carroll_subgap_2021a,mullineauxsanders_topological_2024} that $H^\text{top}(\mathbf{y})$ must possess a diverging eigenvalue at some finite $\mathbf{y}$ away from the interface, corresponding to a zero of the local Green's function passing through the Fermi level as a function of $\mathbf{y}$. This zero creates a local topological phase boundary that transitions the topological invariant from non-trivial at the interface to trivial far away from the interface.

This property hints that when multiple interfaces are introduced into a substrate, as sketched by Fig.~\ref{system-schematic}, their topological classification is sensitive to how far apart they are, not just by how much the quasi-1D bound states hybridise via propagation through the substrate, but also whether their topological extension controlled additionally by the Green's function zeros overlap.
When the separation between the interfaces is much larger than these characteristic lengths, the interfaces will act as individual mixed dimensional phases, classified by a tuple of invariants of the topological Hamiltonian tuned to the position of each interface \cite{tuegel_embedded_2019}. By contrast, for lower separations and sufficiently strong interference, the interfaces will form a topological phase that does not allow for such a simple classification, and whose corresponding topological edge modes will be shared between the interfaces. This implies that topological phases formed by multiple interfaces have a local topological structure beyond a global invariant that simply counts the number of topological edge modes the system will host. In cases where each interface has an equal scattering Hamiltonian, such a local structure may be deduced from symmetry arguments, but in the case of general interfaces we require a tool to study this, which this paper will provide.

The topological structure of materials that lack translational symmetry is conventionally studied through real-space topological invariants. This can be done by recasting a momentum space integral to a real space one, with the locally resolved integrand defining a local topological marker, as is the case for Chern markers \cite{bianco_mapping_2011,caio_topological_2019} and local winding numbers \cite{mondragon-shem_topological_2014,sykes_local_2021}. It can also be done by determining whether the Hamiltonian can be continuously deformed to commute with the position operator, as is the case for the spectral localiser invariants \cite{loring_theory_2015,cerjan_local_2022,cerjan_classifying_2024,rodriguez-vega_dimensional_2025}. However, as argued in Ref.~\citenum{rodriguez-vega_dimensional_2025}, to extract the 1D topological information, these local invariants need to treat the $\mathbf{y}$ coordinates as an internal degree of freedom and integrate over it. Hence no topological invariants currently exist to study the local $\mathbf{y}$ dependent structure at the interface of a mixed dimensional system \cite{rodriguez-vega_dimensional_2025}.

In this paper, we address this deficit by setting up a topological classification method that includes two components. The first provides an efficient global topological classification tool through an enhanced topological Hamiltonian $\mathbf{H}^\text{top}$ that is obtained from the inverse of a block matrix constructed from the full Green's function with position arguments pinned to the various interface positions. The off-diagonal block matrix elements account for the inclusion of interference between interfaces, and hence allows for tracking the transition from distant independent interfaces to a multi-interface topological complex. The second component is a supporting tool providing the spatial resolution, as a function of $\mathbf{y}$, of the topological structure near and between the interfaces. We use for this purpose the family of spatially dependent topological Hamiltonians $H^\text{top}(\mathbf{y})$, defined from the inverse of the full $\mathbf{y}$ resolved Green's function. Although by itself $H^\text{top}(\mathbf{y})$ can only capture the global topological classification for independent interfaces \cite{mullineauxsanders_topological_2024}, it fully incorporates the spatially dependent phase boundaries arising from the zeros of the Green's function, and hence identifies the spatial regions where the topological quasi-1D states are either independently localised or interfere with each other. The two components may be used generally, but we emphasise that only for topologically trivial substrates we can prove that the topological classification is strictly the same as the one that would be obtained through the complete analysis of the higher dimensional system of coupled substrate and interfaces.

The plan of the paper is as follows: In Sec.~\ref{sec:top_H_multiple} we set up the general theory of the global topological Hamiltonian for multiple parallel 1D interfaces embedded in a substrate. For simplicity of the notation and argumentation, we shall consider two-dimensional substrates throughout and write $\mathbf{y} = y$, and we shall assume translational invariance along $x$. However, the discussion is unchanged for higher dimensional substrates and general $x$ dependences.
In Sec.~\ref{sec:top_H_marker} we introduce the $y$ resolved topological Hamiltonian as a local topological marker.
To provide a concrete application we introduce in Sec.~\ref{sec:multiple_interf_sc} a model of a two-dimensional superconductor with embedded spiral magnetic interfaces. Section \ref{sec:two_int} contains the global and local topological analysis for the case of two embedded interfaces. To show how the general analysis can then be extended, we discuss in Sec.~\ref{sec:three_int} also three interfaces. We conclude in Sec.~\ref{sec:conclusions}. The appendices contain the details of some calculations.


\section{Global Topological Hamiltonian for Multiple Interfaces}
\label{sec:top_H_multiple}

For the following discussion we consider a two-dimensional gapped substrate in coordinates $(x,y)$, with one or more interfaces expressed by line scatterers localised at positions $y=y_1, y_2, \dots$ as illustrated in Fig.~\ref{system-schematic}.
To keep the formulation simple we assume that along $x$ there remains translational symmetry or some periodic structure such that the substrate and the interface Hamiltonians are block diagonal in momentum $k_x$. This allows us to treat $k_x$ as a parameter and discuss an effective one-dimensional scattering problem with spatial coordinate $y$. We shall call a quantity local if it is local in $y$, while still being parametrised by $k_x$ otherwise. The assumption of translational invariance is convenient for the standard computation of 1D topological invariants, as these require momentum integrations over translationally invariant systems. For the derivation of topological Hamiltonians it is, however, not required. In this case, the following derivation can just be redone with $k_x$ replaced by a full $x$ dependence. This will lead, through the $T$-matrices below that are then non-diagonal in $x,x'$, to non-sparse 1D topological block matrices. But these can then be topologically analysed through appropriate methods \cite{weststrom_topological_2015,loring_theory_2015,cerjan_local_2022,cerjan_classifying_2024,rodriguez-vega_dimensional_2025}.

It was shown in Ref.~\citenum{mullineauxsanders_topological_2024} that under the conditions stated below, a topological Hamiltonian based on the local Green's function at the interface provides a simple approach to the correct topological classification of the in-gap states emerging at a single interface. This approach avoids issues with projector or partial trace based methods that can fail when the spatial extension of the in-gap states is entangled with their remaining degrees of freedom. In this section we show how this approach is generalised for the case of multiple interfaces.

Let us denote $g(\omega,k_x,y-y')$ the translationally symmetric substrate's Green's function at frequency $\omega$, partially Fourier transformed from momentum $k_y$ to the position differences $y-y'$. This Green's function is a matrix of dimension $M$ in the non-spatial degrees of freedom, such as spin, orbital or particle-hole indices. If we let the $M$ dimensional matrix $H_{V_1}(k_x)$ be the interface Hamiltonian describing scattering at position $y=y_1$, the Green's function in the presence of the single interface, $G^{(1)}$, is determined by the Dyson equation
\begin{align}
	G^{(1)}(&\omega,k_x,y,y') = g(\omega,k_x,y-y')
\nonumber\\
	&+ g(\omega,k_x,y-y_1) T^{(1)}(\omega,k_x) g(\omega,k_x,y_1-y'),
\label{eq:G1}
\end{align}
with the $T$-matrix
\begin{equation} \label{eq:T1}
	T^{(1)}(\omega,k_x) = H_{V_1}(k_x) [ \mathbb{I} -  g(\omega,k_x,0) H_{V_1}(k_x) ]^{-1}.
\end{equation}
A class of topological Hamiltonians is then defined by \cite{mullineauxsanders_topological_2024}
\begin{equation} \label{eq:Htop}
	H^\text{top}(k_x,y) = -\bigl[ G^{(1)}(0,k_x,y,y)\bigr]^{-1},
\end{equation}
and the topological Hamiltonian to characterise the interface states is obtained by $H^\text{top}(k_x,y=y_1)$.

Poles of $T^{(1)}(\omega,k_x)$ within the substrate's energy gap mark the existence of bound interface states, and these match zero eigenvalues of $H^\text{top}(k_x,y_1)$, under the condition that the substrate's Green's function $g$ does not itself produce a zero eigenvalue cancelling a pole. It was shown in Ref.~\citenum{mullineauxsanders_topological_2024} that if indeed $g(0,k_x,0)$ is not singular then $H^\text{top}(k_x,y_1)$ correctly captures any topological phase transition associated with the passing of an interface bound state energy through $\omega=0$. In this case it is also possible to use directly $T^{(1)}(0,k_x)$ as a topological Hamiltonian, yet it often remains advantageous to rely on $G^{(1)}$ instead because the latter generally remains invertible, whereas $T^{(1)}$ may not if $H_{V_1}$ is not invertible, such as when the scatterer couples only to one sublattice type within a unit cell. A further advantage of $G^{(1)}$ comes from a cancellation of the poles by the zeros of $g$ as $y \to \pm \infty$. Far from the interface, the influence of the scatterer vanishes and $G^{(1)} \to g$. We expect then $H^\text{top}(k_x,y)$ to become topologically trivial. Since the $T$-matrix is $y$ independent, this requires from Eq.~\eqref{eq:G1} that a zero of $g(\omega,k_x,y \to \pm \infty)$ cancels the pole of $T^{(1)}(\omega,k_x)$. This is indeed proven to occur in Ref.~\citenum{mullineauxsanders_topological_2024}. It should also be noted that with increasing $y$ the zeros may cross the pole several times in an oscillating way \cite{carroll_subgap_2021a}, which $H^\text{top}(k_x,y)$ would interpret as a sequence of topological phase transitions tuned by $y$.

It is therefore essential to question how useful the local topological Hamiltonian remains when multiple scattering interfaces are introduced at distances comparable with the occurrence of these zeros. From the given arguments, we expect a description by a local topological Hamiltonian to remain adequate as long as the distance between the interfaces exceeds the distance at which the individual single-interface $H^\text{top}$ become trivial. But at smaller distances a purely local topological characterisation may no longer be valid, and the zeros of Green's functions likely provide the criterion when the description needs to change.

To corroborate this conjecture, we consider $N$ interfaces at positions $y_1, \dots, y_N$. The corresponding Green's function
obeys the Dyson equation
\begin{align}
	&G^{(N)}(\omega,k_x,y,y')
	=
	g(\omega,k_x,y-y')
\nonumber\\
	&
	+
	\sum_{j=1}^N g(\omega,k_x,y-y_j) H_{V_j}(k_x) G^{(N)}(\omega,k_x,y_j,y'),
\label{eq:Dyson}
\end{align}
where $H_{V_j}(k_x)$ is the scattering potential of the interface at $y=y_j$. For an otherwise noninteracting system we can recast this Dyson equation into a recursion relation that sequentially adds interfaces to the substrate at positions $y_j$.
The Green's function $G^{(j)}$ for $j$ interfaces at positions $y_1,\dots, y_j$, can be obtained through the recursion
\begin{align}
	&G^{(j)}(\omega,k_x,y,y')=G^{(j-1)}(\omega,k_x,y,y')
\\ \nonumber
	&+ G^{(j-1)}(\omega,k_x,y,y_j)T^{(j)}(\omega,k_x)G^{(j-1)}(\omega,k_x,y_j,y'),
\end{align}
where the $j$-interface $T$-matrix is defined as
\begin{align} \label{eq:Tj}
	&T^{(j)}(\omega,k_x) =
\nonumber\\
	& H_{V_j}(k_x) \left[\mathbb{I}-G^{(j-1)}(\omega,k_x,y_j,y_j) H_{V_j}(k_x)\right]^{-1},
\end{align}
and the starting point of the recurrence relation is $G^{(0)}(\omega,k_x,y,y')=g(\omega,k_x,y-y')$.

The topological Hamiltonian is again defined through Eq.~\eqref{eq:Htop}, with $G^{(1)}$ replaced by $G^{(N)}$.
The recursion relation then allows us to write the topological Hamiltonian evaluated at the position of the last added interface $y=y_N$  as
\begin{align}
	&H^\text{top}(k_x,y_N)
	=
\nonumber\\
	&
	- H_{V_N}(k_x)
	\bigl[T^{(N)}(0,k_x)\bigr]^{-1}
	\bigl[G^{(N-1)}(0,k_x,y_N,y_N)\bigr]^{-1}.
\label{eq:HtopN}
\end{align}
From this form we see that the topological Hamiltonian as expected has zeros matching the poles of $T^{(N)}$. However, it also depends on $\bigl[G^{(N-1)}(0,k_x,y_N,y_N)\bigr]^{-1}$ and hence becomes singular when the $N-1$ interface Green's function passes through a zero at position $y_N$. Such a passage can be triggered by changing the distance between interfaces or by changing the scattering strength. In either case, the topological Hamiltonians before and after the transition of the zero are no longer continuously connected, such that no conclusion about the topological properties before and after can be made. The topological classification by $H^\text{top}$ is valid if the distance between interfaces is large such that each interface can be considered as independent. Indeed then the Green's function near interface $y_j$ matches the corresponding single-interface Green's function up to terms that at $\omega=0$ are exponentially small with the distance to the next interface and the substrate's gap size. The topological Hamiltonians at each $y_j$ provide then the tool to classify the in-gap states at these interfaces. But this fails when interfaces are close enough to interfere with each other, and Eq.~\eqref{eq:HtopN} quantifies this closeness by the passage of a zero of the Green's function with one interface removed through the position of this interface. In this case, $H^\text{top}(k_x,y)$ is no longer reliable.

However, even in the absence of a reliable local topological invariant from the topological Hamiltonian, we can still classify the model by deriving a nonlocal generalisation of $H^\text{top}$ through a generalisation of the $T$-matrix. Turning back to the Dyson equation \eqref{eq:Dyson}, we introduce a multi-interface $T$-matrix $\mathbf{T}$ through
\begin{align}
	&G^{(N)}(\omega,k_x,y,y')
	=
	g(\omega,k_x,y-y') \
	+
\nonumber\\
	&\sum_{j,j'=1}^N g(\omega,k_x,y-y_j) \mathbf{T}_{j,j'}(\omega,k_x) g(\omega,k_x,y_{j'}-y').
\end{align}
By sequentially pinning $y$ and $y'$ to the positions $y_j$, the Dyson equation can be transformed to a $N \times N$ block matrix equation.
If we introduce the block matrices $\mathbf{G}, \mathbf{g}$, and $\mathbf{V}$, with blocks $(j,j')$ given by
\begin{align}
	\mathbf{G}_{j,j'}(\omega,k_x) &= G^{(N)}(\omega,k_x,y_j,y_{j'}),
\\
	\mathbf{g}_{j,j'}(\omega,k_x) &= g(\omega,k_x,y_j-y_{j'}),
\\
	\mathbf{V}_{j,j'}(k_x) &= H_{V_j}(k_x) \delta_{j,j'},
\end{align}
we have
\begin{align}
	\mathbf{G}(\omega,k_x)
	&= \mathbf{g}(\omega,k_x) + \mathbf{g}(\omega,k_x) \mathbf{V}(k_x) \mathbf{G}(\omega,k_x)
\nonumber\\
	&= \mathbf{g}(\omega,k_x) + \mathbf{g}(\omega,k_x) \mathbf{T}(\omega,k_x) \mathbf{g}(\omega,k_x),
\end{align}
with the block $T$-matrix
\begin{equation} \label{eq:TN}
	\mathbf{T}(\omega,k_x)
	= \mathbf{V}(k_x) \bigl[ \mathbb{I} - \mathbf{g}(\omega,k_x) \mathbf{V}(k_x) \bigr]^{-1}.
\end{equation}
A bound state developing at any interface, or between several of them, corresponds to a pole of $\mathbf{T}$ and hence to a pole of $G^{(N)}(\omega,k_x,y,y')$ for general $y,y'$. For the topological classification, as noted above, we require a quantity that does not probe the states locally but incorporates nonlocally the interference between the different interfaces. This physics is indeed contained in the block matrices $\mathbf{T}$ and $\mathbf{G}$. Both satisfy the same symmetries as the full two-dimensional Hamiltonian and have at $\omega=0$ poles or zeros when an in-gap state is crossing the Fermi level.
By analogy with $H^\text{top}(y_1)$ for the single interface case, we can then define a topological block Hamiltonian
\begin{equation} \label{eq:Htop_block}
	\mathbf{H}^\text{top}(k_x) = - [\mathbf{G}(0,k_x)]^{-1}.
\end{equation}
The proof under which conditions this is a suitable topological Hamiltonian follows directly from the proof given in Ref.~\citenum{mullineauxsanders_topological_2024} for the single interface case. Central is that if the full Hamiltonian has a global, $y$ independent symmetry $\Lambda$, then $\Lambda$ is a symmetry individually of the bulk Green's function $g(0,k_x,y)$ and the scattering Hamiltonians $H_{V,j}$, and vice-versa. Consequently $\Lambda$ is also a symmetry of $\mathbf{T}$, $\mathbf{G}$, and $\mathbf{H}^\text{top}$. This means the topological Hamiltonian is subject to the same topological classification as the full Hamiltonian. It then provides the correct topological classification if in the limit of all $H_{V,j}=0$, the remaining matrix $\mathbf{g}(0,k_x)$ remains invertible and topologically trivial. The latter condition of triviality may be relaxed for more general substrates, as long as $\mathbf{g}(0,k_x)$ remains non-singular, and allows then for tracking relative changes of topological invariants. But only by imposing triviality we can guarantee continuous connectivity to the atomic limit and the same classification as obtained by the full Hamiltonian.

Since $\mathbf{T}$ contains all the effect of the scattering, it remains possible to use it directly as the topological Hamiltonian too, such as
\begin{equation}
		\mathbf{H}^\text{top}(k_x) = - \mathbf{T}(0,k_x) \quad \text{(alternative)},
\end{equation}
with the minus sign required in order to have the same topological numbers as Eq.~\eqref{eq:Htop_block}. In this case, topological transitions occur by the Fermi surface crossing of poles instead of zeros.

The advantage of choosing $\mathbf{G}$ in Eq.~\eqref{eq:Htop_block} for the topological Hamiltonian, however, is that it is likely a nonsingular matrix even if $\mathbf{T}$ is non-invertible, such as when any $H_{V_j}$ is non-invertible. This is the same argument as given for the single interface case above. We have verified though that even in this case it may be possible to save $\mathbf{T}$ as a topological Hamiltonian. Through the definitions of Eqs.~\eqref{eq:TN} or \eqref{eq:Tj} the $T$-matrices remain well-defined, and if their zero space is then projected out, they may remain applicable for the topological classification. Caution should apply, however, if $\mathbf{G}$ itself is projected onto its subspace of non-zero eigenvalues, since some discarded eigenvectors may arise from the zeros of $\mathbf{g}$ and hence negate a continuous connection of the projected $\mathbf{G}$ to the atomic limit.

When the block topological Hamiltonian is well-defined, its invariant fully classifies the model. As such it will be referred to as the global topological invariant, in the sense that it classifies all interfaces together and counts the total number of edge modes the system will host when an edge is introduced \cite{neupert_shiba_2016,kreisel_tunable_2021,mullineauxsanders_topological_2024}.

As an illustration, let us consider two interfaces. Equation \eqref{eq:TN} can be solved by block matrix inversion
and leads to
\begin{equation}
	\mathbf{T}(\omega,k_x)
	= \begin{pmatrix}
		T_1 F_1 & T_1 \mathbf{g}_{1,2} T_2 F_2
		\\
		T_2 \mathbf{g}_{2,1} T_1 F_1
		  & T_2 F_2
	\end{pmatrix},
	\label{eq:T-block}
\end{equation}
where for a more compact notation we have suppressed the indices $(\omega,k_x)$ on the right-hand side.
In the latter equations we have introduced the single-interface $T$-matrices
\begin{align}
	T_j(\omega,k_x) =  H_{V_j} \bigl[ \mathbb{I} - \mathbf{g}_{j,j}  H_{V_j}\bigr]^{-1},  \quad j =1,2,
\end{align}
which for $j=1$ equals Eq.~\eqref{eq:T1}, and the further matrices
\begin{align}
	\label{eq:F1}
	F_1(\omega,k_x) &= \bigl[ \mathbb{I} - \mathbf{g}_{1,2} T_2 \mathbf{g}_{2,1} T_1 \bigr]^{-1},
\\
	\label{eq:F2}
	F_2(\omega,k_x) &= \bigl[ \mathbb{I} - \mathbf{g}_{2,1} T_1 \mathbf{g}_{1,2} T_2 \bigr]^{-1}.
\end{align}
For individual interfaces $j=1,2$, in-gap quasi-1D bands are given by the poles of the $T_j$-matrices.
For the coupled interfaces this condition is replaced by the poles of $\mathbf{T}$.

The matrices $F_{1,2}$ thus take here the important role. From Eqs.~\eqref{eq:F1} and \eqref{eq:F2} we see that they have a zero whenever $T_j$ has a pole, and instead the poles of $F_{1,2}$ themselves characterise the bound states of the two-interface system. This is equivalent to the condition
\begin{gather}
	\label{F-matrix-pole-condition}
	\det\bigl\{[F_j(0,k_x)]^{-1}\bigr\} = 0,
\end{gather}
for any $j=1,2$
For large distances $R = y_1-y_2$ between the interfaces, $g(0,k_x,\pm R)$ becomes exponentially suppressed, and these poles asymptotically reconstruct those of the individual $T_j$. The topological classification through the individual local topological Hamiltonians then remains valid. As $R \to 0$, on the other hand, the significance of $g(0,k_x,\pm R)$ increases and can lead to a qualitative disconnection from the large $R$ limit, requiring then the nonlocal block description of Eq.~\eqref{eq:Htop_block} for the topological characterisation.


\section{Local topological Hamiltonian as a local marker}
\label{sec:top_H_marker}

While the global invariant from Eq.~\eqref{eq:Htop_block} can fully classify the model, it cannot give any information about the local structure of the phase. For example, the global invariant $\nu$ may be $\nu=2$, but it is unclear whether this is a phase where each interface hosts a single edge mode or whether one is trivial and one hosts two modes. Therefore we require a local topological marker to quantify these differences in local structures. Markers have been derived for all symmetry classes, with examples being the Spectral Localiser invariant or local Chern markers, but these all assume a phase of pure dimension. Localiser invariants have been applied to mixed dimensional topological phases to study the dimensional crossover between a two and one dimensional topological phases in a model of an island of magnetic impurities in a superconductor which was then flattened into an interface \cite{rodriguez-vega_dimensional_2025}. However 1D markers had to be applied by considering the $y$-coordinate as an internal degree of freedom, with no local resolution perpendicular to the interfaces. A further suggestion for diagnosing the local structure of mixed-dimensional topological phases is based on reduced projector invariants \cite{tuegel_embedded_2019}, but their use is subtle \cite{mullineauxsanders_topological_2024}. The reduction consists of a truncation of the spatial region around an interface, and requires that there is little entanglement between the kept and the truncated subsystems, with no a priori knowledge on how large the subsystems need be chosen. This issue is indeed equivalent to the issue with the zeros of the Green's function, so that for the local resolution the reduced projector method cannot be applied.

Instead, as mentioned in the introduction, we argue that the local topological Hamiltonian,
\begin{equation} \label{eq:H_top_kx_y}
	H^\text{top}(k_x,y) = - \bigl[ G^{(N)}(0,k_x,y,y) \bigr]^{-1},
\end{equation}
with its spatial resolution and no truncation of degrees of freedom, is a natural choice for a local topological marker, as long as we are conscious that the global topological classification has to arise from a block topological Hamiltonian, Eq.~\eqref{eq:Htop_block}, as described above. We shall thus use the topological Hamiltonian as a supporting tool for the local topological structure, and illustrate its usefulness by solving a model of two and three magnetic interfaces embedded into an $s$-wave superconductor.
We have indeed seen above that when the $N$th interface lies well beyond the range of the zero of the Green's function incorporating scattering on the $N-1$ interfaces, then it can be classified individually by the local topological Hamiltonian. Therefore, the zeros of the local Green's function contain information about the local structure of the topological phase, which makes the locally resolved invariant of the topological Hamiltonian, $H^\text{top}(k_x,y)$, the natural choice for a local topological marker.


\section{Multiple magnetic interfaces in a superconductor}
\label{sec:multiple_interf_sc}

For a concrete application, we focus on a model of spiral magnetic interfaces embedded into a 2D $s$-wave superconductor substrate. Topological superconductivity induced by magnetic impurities in superconductors has been a topic of intense study over the last decade. A magnetic single impurity in an even-parity superconductor creates a local magnetic field, breaking apart Cooper pairs, lowering the superconducting gap and binding Yu-Shiba-Rusinov electronic modes \cite{yuluh_bound_1965,shiba_classical_1968,rusinov_superconductivity_1969,balatsky_impurityinduced_2006}. When a 1D chain of impurities form an interface in the superconductor, quasi-1D in-gap bands are formed. Topological transitions can be induced by ordering the magnetic impurities in a spiral pattern, as it may occur by self-organisation such as via the Ruderman-Kittle-Kasuya-Yoshida (RKKY) interaction \cite{braunecker_interplay_2013,klinovaja_topological_2013,vazifeh_selforganized_2013,kim_helical_2014,christensen_spiral_2016}.

Such magnetic chains form the scattering interfaces. We treat the magnetic impurities as classical spins that have formed for each interface at $y=y_j$ a spiral order, with the impurities providing a magnetic scattering interface running along the $x$ direction, described by the magnetisation
\begin{equation}
	M_j(x)=
	\bigl(\cos(2k_{m,j} x+\phi_j),\pm\sin(2k_{m,j} x+\phi_j),0\bigr).
\end{equation}
In this expression $k_{m,j}$ is the pitch of the spiral. For a given system the pitch is fixed, but it will be treated here as a tuning parameter. The $\pm$ sign provides the chirality of the spiral, and the offset $\phi_j$ is meaningful only when multiple interfaces must be compared. To avoid obscuring the main physics with extra parameters we shall choose equal $k_{m,j} = k_m$ and $\phi_j=0$ for all interfaces $j$, and choose positive chirality with $+\sin(2k_m x)$ throughout.
It should be mentioned though that a full exploration of this model may require a full, self-consistent determination of the relative phase between the different spirals. For instance, in the corresponding 1D ladder model, it has been shown \cite{maska_unconventional_2021} that a $\pi$ phase shift may arise between the magnetic spirals on the two rungs of the ladder.
The equality of all $k_m$ is a natural assumption for self-organised spiral orders, and it allows us to conveniently restore translational symmetry along $x$ by the gauge transformation below. For different $k_m^{(j)}$, translational restoration is generally not possible and, as mentioned at the start of Sec.~\ref{sec:top_H_multiple}, a full non-diagonal $x$ dependence would need to be maintained without, however, affecting the validity of the topological Hamiltonians for the classification.

We note also that we have chosen only planar spirals and magnetic axes such that the spirals are confined to the magnetic-$(x,y)$ plane. These axes do not need to align with the spatial $(x,y)$ axes though. With this choice, the spirals can be unwound by transforming to the rotating frame via the gauge transformation $c^\dagger_{x,y,\sigma}\rightarrow e^{ik_m\sigma x}c^\dagger_{x,y,\sigma}$ \cite{braunecker_spinselective_2010}. This maps the magnetisation to $M(x)=(1,0,0)$ and hence restores the translational invariance. But introduces to the Bloch bands a spin-dependent momentum shift $k_x\rightarrow k_x+\sigma k_m$ for $\sigma = \pm$ along the magnetic $z$ direction. This transformation creates thus an effective spin-orbit coupling along $x$ \cite{braunecker_spinselective_2010}.

With these considerations the model becomes
\begin{equation}
	\label{two-interface-model}
	\mathcal{H}=\mathcal{H}_S + \sum_{j=1}^N \mathcal{H}_{V_j}.
\end{equation}
Here $\mathcal{H}_S$ is the Hamiltonian for a superconducting substrate described by a two-dimensional square lattice with lattice constant $a=1$ (setting the unit of length), given in mixed $(k_x,y)$ space by
\begin{align}
	&\mathcal{H}_S
	=
	\sum_{k_x,y,\sigma}
		\bigl[
			-
			2t\cos(k_x+\sigma k_m)
			-
			\mu
		\bigr]
		c^\dagger_{k_x,y,\sigma} c_{k_x,y,\sigma}
\nonumber\\
	&+
	\sum_{k_x,y,\sigma}
		\bigl(
			- t c^\dagger_{k_x,y+1,\sigma} c_{k_x,y,\sigma}
			+ \Delta c^\dagger_{k_x,y,\uparrow}c^\dagger_{-k_x,y\downarrow}
			+\text{h.c.}
		\bigr),
\end{align}
where $c_{k_x,y,\sigma}$ are the electron operators, $t$ is the hopping integral, $\mu$ is the chemical potential, and $\Delta$ is the superconducting pairing amplitude. The coordinates $y$ are integers labelling the site coordinates, and $\sigma = \uparrow, \downarrow$ is the spin $z$ projection, which we shall label also $\sigma = +,-$ whenever a sign is required.

Each magnetic interface $j$ is described by the Hamiltonian
\begin{equation}
	\mathcal{H}_{V_{j}}=V_{m,j}\sum_{k_x}c^\dagger_{k_x,y_j,\uparrow}c_{k_x,y_j,\downarrow}+ \text{h.c.},
\end{equation}
which is obtained from the spiral scattering potential with strength $V_{m,j} M_j(x)$ after the unwinding by the gauge transformation.
In the spin $\sigma$ and particle-hole $\tau$ basis the latter Hamiltonians give rise to the matrices $H_{V_j}(k_x)$ considered
for the Green's functions earlier.

If we denote by $\sigma^{x,y,z}$ and $\tau^{x,y,z}$ the Pauli matrices in spin and particle-hole space, respectively, and by $K$ the complex conjugation operator, we note that
the Hamiltonian $\mathcal{H}$ is in the BDI symmetry class, with chiral $\mathcal{C}=\tau^y\sigma^x$, time reversal $\mathcal{T}=\tau^z\sigma^zK$, particle-hole $\mathcal{P}=i\tau^xK$, and inversion symmetry $\mathcal{I}=\tau^z\sigma^x$. As such it is classified by a $\mathbb{Z}$ invariant \cite{chiu_classification_2016}.

The retarded Green's function of the superconducting substrate was evaluated in Ref.~\citenum{mullineauxsanders_topological_2024} to be
\begin{gather}
	g(\omega,k_x,y)=g^\uparrow(\omega,k_x,y)\sigma^\uparrow+g^\downarrow(\omega,k_x,y)\sigma^\downarrow,
\end{gather}
where $\sigma^{\uparrow/\downarrow}=(1\pm\sigma^z)/2$ and
\begin{equation} \label{eq:g_sigma}
	g^\sigma(\omega,k_x,y)
	=
	\frac{-\xi_-(\omega_+ + \sigma \Delta \tau^x)+i\xi_+\sqrt{\Delta^2-\omega_+^2} \tau_z}{t^2(z_1-z_2)},
\end{equation}
for $\omega_+=\omega+i0^+$. We set $\hbar=1$ throughout.
In Eq.~\eqref{eq:g_sigma}, $\xi_\pm$ are, for $|\omega|<\Delta$, the amplitudes
\begin{equation}
	\label{xi-function-definition}
	\xi_\pm=\frac{z_1^{|y|}}{(z_1-z_3)(z_1-z_4)}\pm\frac{z_2^{|y|}}{(z_2-z_3)(z_2-z_4)},
\end{equation}
where we have defined
\begin{align}
	z_{1,2} = z_{\pm,\sign(\mu_{k_x}^\sigma)}, \quad
	z_{3,4} = z_{\pm,-\sign(\mu_{k_x}^\sigma)},
	\label{eq:def_z_1234}
\end{align}
for the $\sigma$ dependent poles
\begin{align}
	z_{\pm_1,\pm_2}
	&=
	\frac{1}{2t}
	\left[
		\mu^\sigma_{k_x}
		\pm_1
		i
		\sqrt{\Delta^2-\omega^2}
	\right]
\nonumber\\
	&\pm_2
	\frac{1}{2}\sqrt{\frac{1}{t}\left(\mu^\sigma_{k_x}\pm_1 i \sqrt{\Delta^2-\omega^2}\right)^2-4},
	\label{pole-definition}
\end{align}
with independent signs $\pm_1, \pm_2$ and $\mu^\sigma_{k_x}=\mu+2t\cos(k_x+\sigma k_m)$.

As $z_1^*=z_2$, the spatial decay of $\xi_\pm$ and therefore the Green's function satisfies $g^\sigma(\omega,k_x,y)\propto e^{-|y|/\zeta}$, as is expected for a gapped model, with the decay length $\zeta=-1/\ln(|z_1|)$.
We remark also that $g(\omega,k_x,y) = g(\omega,k_x,|y|)$ for $|\omega| < \Delta$ so that
$\mathbf{g}_{j,j'} = \mathbf{g}_{j',j}$.


\section{Two interfaces}
\label{sec:two_int}

\subsection{Two symmetric interfaces}
\label{sec:two_symm}

When the interfaces are added to the superconductor, quasi-1D in-gap bands are formed that can be tuned through a topological phase transition. We for now focus on the case of two interfaces, where the interfaces are symmetric, meaning $V_{m,1}=V_{m,2}=V_m$.
As a consequence, $F_1 = F_2$ in Eqs.~\eqref{eq:F1} and \eqref{eq:F2}, and the critical scattering strength for the topological phase transition can be found from
\begin{equation}
	\det\bigl\{[F_j(0,k_x)]^{-1}\bigr\} = 0,
\end{equation}
for either $j$. This equation is solved in Appendix~\ref{app:critical-scattering-strength} and leads for $R = y_1-y_2$ to the eight critical scattering strengths
\begin{gather}
	V_{m,k_x,\pm_1,\pm_2}^{*}
	=
	\pm_1
	\left\{
		\left[g_{pp}(0,k_x,0) \pm_2 g_{pp}(0,k_x,R)\right]^2
	\right.
\nonumber\\
	\left.
		+
		\left[g_{ph}(0,k_x,0) \pm_2 g_{ph}(0,k_x,R)\right]^2
	\right\}^{-1/2},
\end{gather}
labelled by the independent signs $\pm_1, \pm_2$ and the time-reversal invariant momenta $k_x = 0, \pi$.
In this expression, $g_{pp}(\omega,k_x,y)$ and $g_{ph}(\omega,k_x,y)$ are the particle-particle and particle-hole terms of $g^\uparrow(\omega,k_x,y)$. Explicitly the critical scattering strengths become (see Appendix~\ref{app:critical-scattering-strength})
\begin{gather}
	\label{symmetric-critical-scattering}
	V_{m,k_x,\pm_1,\pm_2}^{*}
	=
	\pm_1\frac{V_{m,k_x}^{*(1)}}{\sqrt{(1\pm_2z_1^{|R|})(1\pm_2z_2^{|R|})}},
\end{gather}
where $V_{m,k_x}^{*(1)}$ is the critical scattering strength of a single spiral magnetic interface, given by \cite{mullineauxsanders_topological_2024}
\begin{gather}
	V_{m,k_x}^{*(1)}
	=
	\Bigl\{
		\Delta^4 + 2\Delta^2 \left[(\mu+2t\cos(k_x+k_m))^2+4t^2\right]
\nonumber\\
		+ \left[(\mu+2t\cos(k_x+k_m))^2 - 4t^2 \right]^2
	\Bigr\}^{1/4}.
\end{gather}
\begin{figure*}
	\centering
	\includegraphics[width=\textwidth]{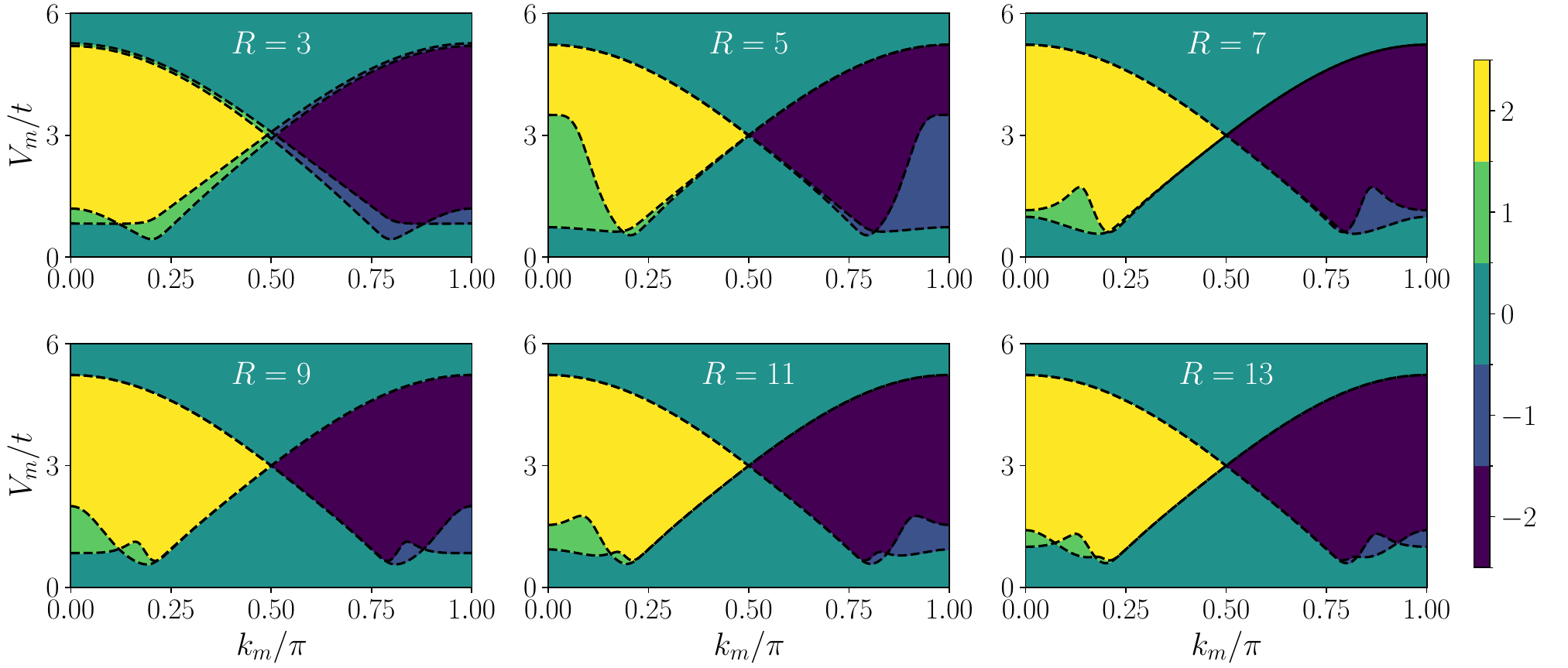}
	\caption{%
		Topological phase diagrams as a function of $k_m$ and $V_m$, showing the winding number $W$ of the model defined in Eq.~\eqref{two-interface-model} with two identical interfaces ($N=2$) for $\Delta=0.1t$, $\mu=-3.6t$, $V_{m,1}=V_{m,2}=V_m$, and $k_{m,1} = k_{m,2} = k_m$, plotted for various values of the interface distance $R$, given in units of the lattice spacing $a=1$. Black dashed lines show the analytical phase boundaries defined in Eq.~\eqref{symmetric-critical-scattering}. For most of the phase diagram, where the hybridisation between the two interfaces is sufficiently weak, the phase diagram resembles that of a single interface model \cite{carroll_subgap_2021a,mullineauxsanders_topological_2024}, with $W=\pm 2$ counting the two individual topological phases. However, for low $V_m$ and $k_m$ near $0$ or $\pi$, there are sizeable regions even for large $R$ where the hybridisation is large enough to produce a $W=\pm 1$ topological phase that is shared between the two interfaces. The size of these regions does not monotonically decrease as $R$ is increased.}
	\label{fig:symmetric-two-interface-phase-diagram}
\end{figure*}%
The relevant topological invariant for a 1D class BDI topological phase is the winding number, $W$ \cite{chiu_classification_2016}. This is defined by transforming the Hamiltonian into the eigenbasis of the chiral symmetry operator, $\mathcal{C}$, leaving a Hamiltonian with only off-diagonal blocks,
\begin{equation}
	\mathcal{H}
	=
	\begin{pmatrix}
		0 & \mathscr{h} \\
		\mathscr{h}^\dagger& 0
	\end{pmatrix}.
\end{equation}
Since the topological Hamiltonian is obtained from the Green's function at $\omega=0$ it preserves the off-diagonal structure
\begin{equation}
	\mathbf{H}^{\text{top}}(k_x)
	=
	\begin{pmatrix}
		0 & \mathbf{h}(k_x) \\
		\mathbf{h}^\dagger(k_x) & 0
	\end{pmatrix},
\end{equation}
where the off-diagonal block, $\mathbf{h}(k_x)$, will be referred to as the chiral decomposition of the Hamiltonian. The mapping $k_x\rightarrow\det[\mathbf{h}(k_x)]$ defines a curve in the complex plane, which is topologically classified by the winding number
\begin{equation} \label{eq:W}
	W
	=
	\frac{1}{2\pi i} \int_{-\pi}^{\pi} dk_x \frac{\partial_{k_x}\det[\mathbf{h}(k_x)]}{\det[\mathbf{h}(k_x)]} \ \ \in \mathbb{Z}.
\end{equation}
The latter expression counts the number of times the complex phase of $\det[\mathbf{h}(k_x)]$ winds around the origin, $\det[\mathbf{h}(k_x)]=0$, when $k_x$ scans across the Brillouin zone. A phase with $W=0$ can be continuously deformed such that $\det[\mathbf{h}(k_x)]$ is constant and all excitations are localised within the unit cell, defining the trivial atomic limit \cite{hughes_inversionsymmetric_2011}.

The topological phase diagram derived from the effective topological block Hamiltonian in Eq.~\eqref{eq:Htop_block} is shown in Fig.~\ref{fig:symmetric-two-interface-phase-diagram} as a function of $k_m$ and $V_m$ for a selection of distances $R = y_1-y_2$. There are four topological phases, with $W=\pm 1,\pm 2$, with the phase boundaries approaching those of a single interface and suppressing the $W=\pm1$ phases as $R$ is increased, because of the exponential suppression of $g(0,k_x,R)$. Due to the inversion symmetry of the superconducting substrate, the model has an inversion symmetry about the midpoint between the interfaces ($y=0$). Hence, the four in-gap bands group in two particle-hole symmetric pairs, one that is even about $y=0$ and one that is odd \cite{poyhonen_majorana_2014}. For a finite $R$, there is a finite energy splitting between these two sets of bands caused by the hybridisation of modes localised to each interface. The two sets of gap closures $V_m=V^*_{m,k_x,+,\pm}$ correspond to gap closures of even and odd bands respectively at $k_x=0,\pi$ and hence as the distance between the interfaces increases, this energy splitting is suppressed and the wavefunctions can be written in a basis localised to one of the interfaces.

The topological block Hamiltonian therefore entirely captures the expected physics, and the direct analysis of the winding numbers matches perfectly the analytically determined phase boundaries set by the scattering strengths $V^*_{m,k_x,\pm_1,\pm_2}$ given by Eq.~\eqref{symmetric-critical-scattering}.


\subsection{Local Invariant of the Topological Hamiltonian}
\begin{figure*}
	\centering
	\includegraphics[width=\textwidth]{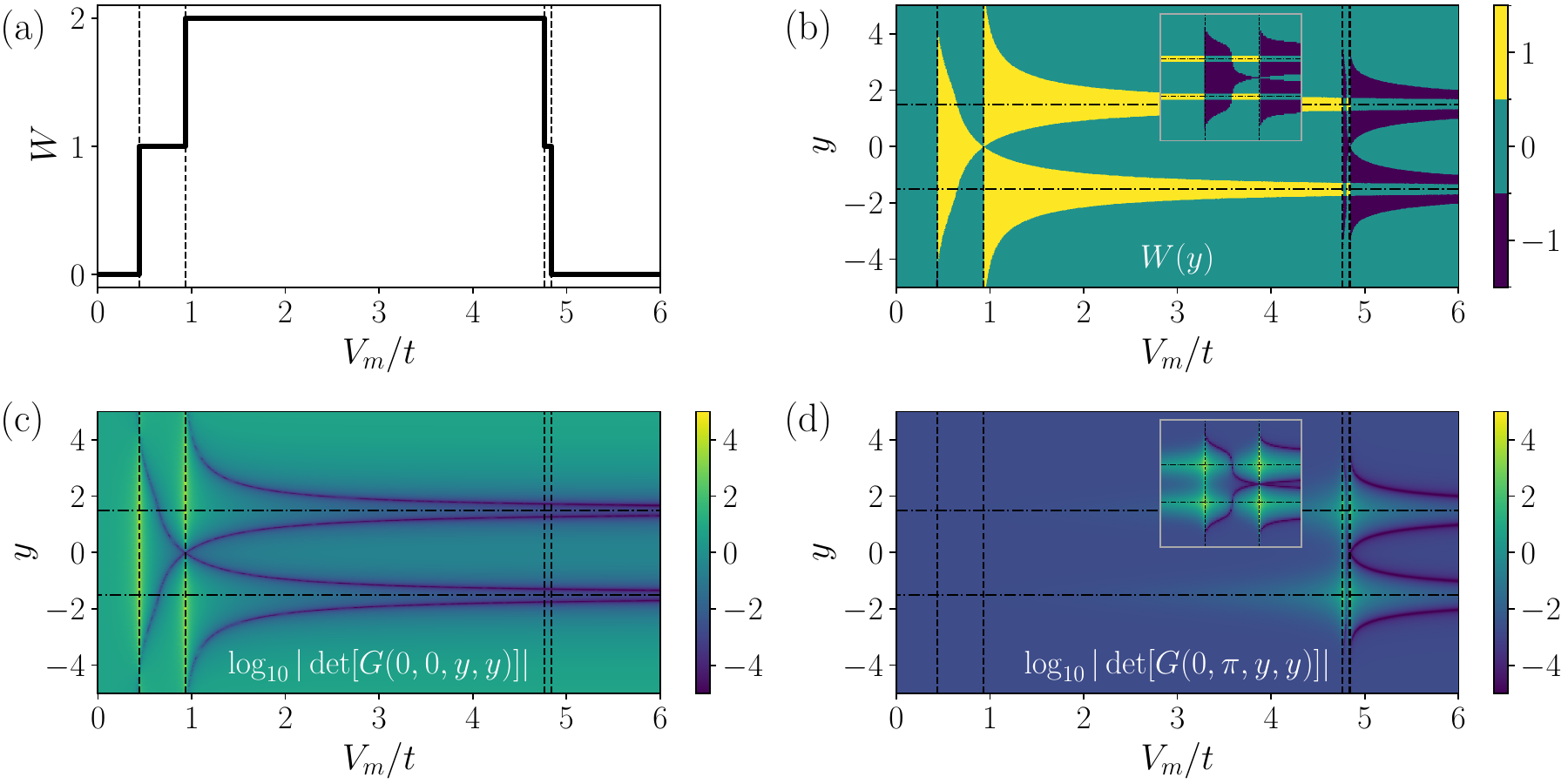}
	\caption{%
		Global and local invariants of a model of two symmetric spiral magnetic interfaces embedded at positions $y_1=R/2$ and $y_2=-R/2$ into a superconductor for $\mu=-3.6t$, $\Delta=0.1t$, $k_m=k_F$, and $R=3$.
		(a) Global invariant $W$ as a function of $V_m$. Vertical dashed lines in all panels show the transitions between the phases $W=0,1,2$.
		(b) Spatial resolution of the topological phases through the local invariant $W(y)$, obtained from $H^\text{top}(k_x,y)$. The inset shows a zoom onto the narrow $W=1$ region at large $V_m$.
		For the $W=1$ phases $W(y)$ illustrates how the topologically non-trivial region extends between, and beyond, the interfaces, whereas for $W=2$ there are separate regions around each interface.
		Note that on each interface, $W(y_{1,2})$ produces the correct topological classification for $W=0,2$ but not for $W=1$. At large $V_m$ the local marker would also identify regions with $W(y)=-1$ away from the interfaces.
		(c,d) Plots of $\log_{10}|\det[G(\omega=0,k_x,y,y)]|$ for $k_x=0,\pi$ and $G=G^{(2)}$, using an imaginary regulator $i0^+ \to 10^{-5}i$. The plotted data demonstrates that the local invariant is controlled by the positions of zeros of the Green's function which surround each interface and merge when they are sufficiently close. The inset in panel (d) is a zoom equivalent to that in panel (b).
	}
	\label{fig:symmetric-interface-results}
\end{figure*}
\begin{figure}
	\centering
	\includegraphics[width=\columnwidth]{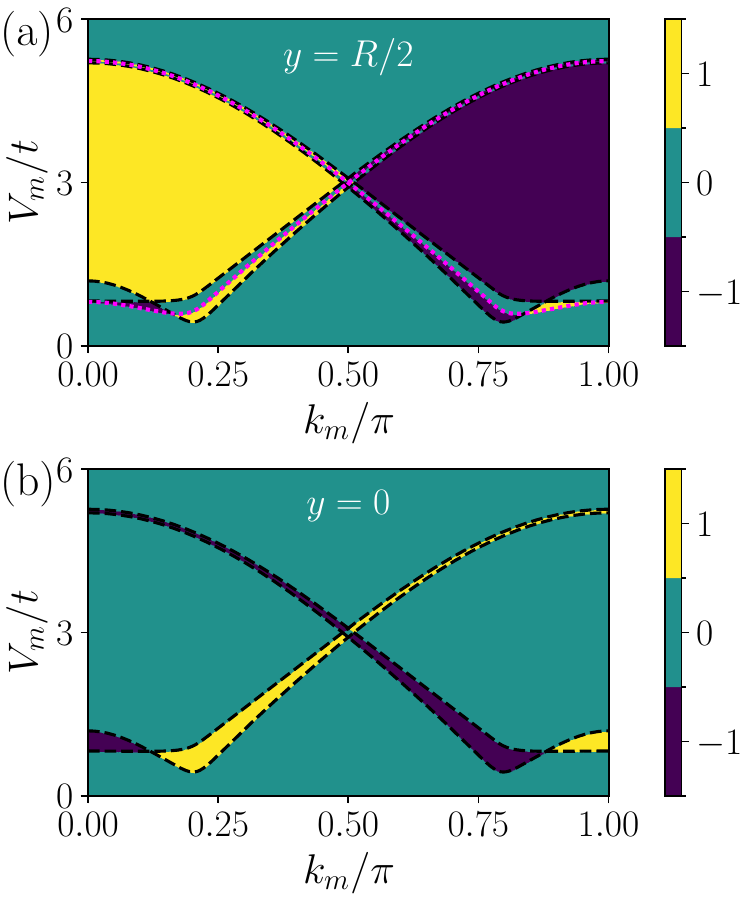}
	\caption{%
		Local invariant $W(y)$, obtained from $H^\text{top}(k_x,y)$, for fixed $y = y_1 = R/2$ on one of the interfaces [panel (a)] and $y= 0$ in the middle between the interfaces [panel (b)] as a function of $k_m$ and $V_m$, for otherwise the same parameters as in Fig.~\ref{fig:symmetric-interface-results}.
		Black dashed curves mark the phase boundaries by the global invariant $W$ as in Fig.~\ref{fig:symmetric-two-interface-phase-diagram}. The magenta dotted lines in panel (a) show where the Green's function $G(0,k_x=0,\pi,y_1,y_1)$ passes through a zero, as calculated in Appendix \ref{app:single_zeros}.
		The clear differences of panel (a) to the global phase diagram of Fig.~\ref{fig:symmetric-two-interface-phase-diagram} illustrate the sensitivity of the topological phase to the local properties of the eigenstates, and in particular the role of the Green's function zeros.
		Non-zero values of $W(0)$ in panel (b) show regions where no individual separation between the interfaces is possible and in-gap states are entirely shared between both interfaces. Both panels show also that a local topological invariant cannot capture the full phase diagram of the global invariant of Fig.~\ref{fig:symmetric-two-interface-phase-diagram}.
	}
	\label{fig:symmetric-interface-local-invariants}
\end{figure}
\begin{figure*}
	\centering
	\includegraphics[width=\textwidth]{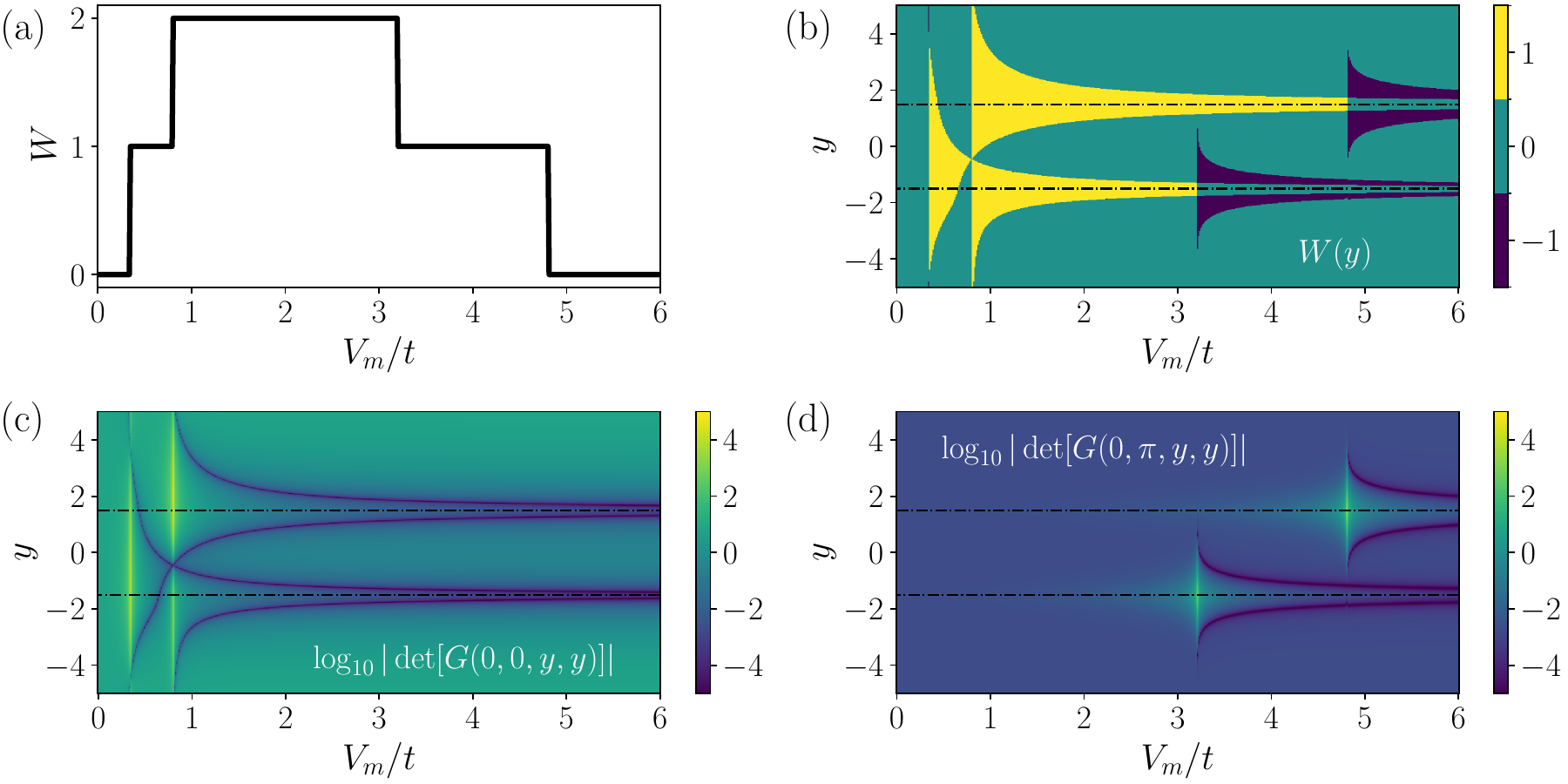}
	\caption{%
		Global and local invariants of two asymmetric interfaces at positions $y_{1,2}$ with parameters
		as in Fig.~\ref{fig:symmetric-interface-results} but different scattering strengths
		$V_{m,1}$ at $y_1$ and $V_{m,2} = 1.5 V_{m,1}$ at $y_2$.
		(a) Global invariant $W$ as a function of $V_m$. Vertical dashed lines in all panels show the transitions between the phases $W=0,1,2$.
		(b) Spatial resolution of the topological phases through the local invariant $W(y)$, obtained from $H^\text{top}(k_x,y)$, marking the spatial spread of the topologically non-trivial regions about the interfaces. The $W=2$ phase with independent topological regions, and the $W=1$ phase at low $V_{m,1}$ are similar to Fig.~\ref{fig:symmetric-interface-results}. The $W=1$ phase at larger $V_{m,2}$ instead is entirely concentrated on the $y_1$ interface as the $y_2$ interface with the larger $V_{m,2}$ transitions already earlier to a topologically trivial state. The spatial extent of the regions with $W(y)\neq 0$ about the interfaces is again controlled by the zeros of the Green's function, as illustrated in plots (c,d) with $\log_{10}|\det[G(\omega=0,k_x,y,y)]|$ for $k_x=0,\pi$, respectively, and $G=G^{(2)}$.}
	\label{fig:top-ham-invariant-asymmetric-interfaces}
\end{figure*}
The topological properties of the $W=\pm 1,\pm 2$ phases can be interpreted using the inversion symmetry of the model. In the $W=\pm2$ phases, when a surface to the vacuum is introduced by cutting the system perpendicularly to the interfaces at some fixed $x$ value, two Majorana zero modes will appear, one bound to the end of each interface. As such, the system can be thought of hosting two topological phases, one bound to each interface. By contrast, the $W=\pm 1$ phases will only host a single Majorana zero mode at each edge and so the model can be considered as hosting a single topological phase shared between the interfaces. The local structure of these two cases will be distinct, with the former having zero modes well localised to one interface and the latter shared across both.

This local structure is not apparent in the global topological invariant calculated from the topological block Hamiltonian. In the case of symmetric interfaces, the local structure could be intuited simply by the fact that the modes must be inversion symmetric about the midpoint between the interfaces. However we need a quantitative tool when this symmetry is not present as considered later. As argued in Sec.~\ref{sec:top_H_marker} we will use the local topological Hamiltonian of Eq.~\eqref{eq:H_top_kx_y},
\begin{equation} \label{eq:H_top_local}
	H^\text{top}(k_x,y) = - \bigl[G^{(N)}(0,k_x,y,y)\bigr]^{-1},
\end{equation}
for this purpose, specialising here to the case $N=2$ of the two identical interfaces.
Although $H^\text{top}(k_x,y)$ alone cannot classify the model, it can be used to determine the locally resolved structure of the topological phase.

This is shown in Fig.~\ref{fig:symmetric-interface-results}. We show data for the symmetric two interfaces at the distance of $R=3$ lattice spacings, matching the top left diagram in Fig.~\ref{fig:symmetric-two-interface-phase-diagram}. We choose a fixed spiral winding wavenumber $k_m = k_F \approx 0.64 \approx 0.20 \pi$ in units of inverse lattice spacing, corresponding to a vertical cut in Fig.~\ref{fig:symmetric-two-interface-phase-diagram} through the minimum of the lower critical scattering strength $V_m^*$.
Figure~\ref{fig:symmetric-interface-results} (a) shows the global winding number $W$ as a function of $V_m$, equal to the vertical cut in Fig.~\ref{fig:symmetric-two-interface-phase-diagram}, with the clear appearance of a $W=1$ phase arising from in-gap states distributed between the two interfaces. To corroborate this interpretation we make use of the local topological Hamiltonian $H^\text{top}(k_x,y)$, with which we plot in Fig.~\ref{fig:symmetric-interface-results} (b) a local winding number $W(y)$ obtained by using the chiral decomposition of $H^\text{top}(k_x,y)$ instead of $\mathbf{H}^\text{top}(k_x)$ in Eq.~\eqref{eq:W}.
For clarity we illustrate the spatial dependence using continuous $y$ values, performing an analytic continuation of the Green's function result from the integer lattice site coordinates. In numerical studies of real materials a similar continuation may be obtained by convolving the discrete coordinates with matching Wannier states though. Panel (b) shows clearly that the global change of phase, marked by the vertical dashed lines at the critical $V_m^*$ values, is accompanied by the local definitions of spatial $y$ ranges that confine the topological structure to the interfaces. These ranges are bounded by the Green's function zeros, which we demonstrate by plotting $|\det G(0,k_x,y,y)|$ on a logarithmic scale in panel (c) for $k_x=0$ and in panel (d) for $k_x=\pi$. The zeros are shown by the dark lines splitting off at infinity from the vertical, bright phase transition lines and converge with increasing $V_m$ to the interface positions $y_{1,2}$.

For the $W=2$ phase the result of $W(y)$ in Fig.~\ref{fig:symmetric-interface-results} (b) matches the expectation of localisation near the individual interfaces. For the $W=1$ phase there is instead a clear concentration to the centre between the interfaces. The figure shows also that for small $V_m$ values, the width of the topological region can spread beyond the region confined between the interfaces. Notable is furthermore that the return to the trivial $W=0$ phase at large $V_m$ is satisfied at the interface positions $y=y_1,y_2$ but that in a region away from the interfaces the local winding number picks up $W(y)=-1$ and would produce a false positive if interpreted uncritically. The reason is that, as shown in panels (c) and (d), a zero cannot appear or disappear without a singular behaviour, which is here provided only through the global singularities marked by the vertical lines.

The need of distinguishing between the global and local topological invariants is further shown in Fig.~\ref{fig:symmetric-interface-local-invariants} where we plot diagrams similar to Fig.~\ref{fig:symmetric-two-interface-phase-diagram} using $W(y)$ instead of the global $W$ with $y$ set to one of the interfaces at $y=y_1=R/2$ in panel (a) and to the centre between the interfaces at $y=0$ in panel (b). While $W(y_1)$ captures correctly the phases at $W=0,2$, it fails to do so in the $W=1$ regions, as already seen in Fig.~\ref{fig:symmetric-interface-results} for $k_m=k_F$. In panel (a) we also corroborate that the the zeros of the Green's function, shown by the magenta dotted lines and computed in Appendix \ref{app:single_zeros}, continuously mark the transition of $W(y)$ throughout the phase diagram. Probing $W(y=0)$ instead as shown in panel (b) provides another indicator for the spatial spread and entanglement of the two interfaces. In the $W=0,2$ phases the centre point is always marked as trivial, but for $W=1$ it jumps to a non-zero value, and hence confirms the cross-talk between the interfaces. It should be noted though that $W(0)\neq 0$ for the entire region of $W=1$ is a consequence of the fine tuned equality of the two interfaces. As already Fig.~\ref{fig:symmetric-interface-results} (b) shows, tuning $y$ away from the centre causes an immediate reduction of the range where $W(y) \neq 0$.
Overall this confirms that the local topological marker must not be used uncritically for the topological classification. But it provides indeed a useful tool to track when interfaces can be considered as independent or not.

\subsection{Inequivalent interfaces}

While the local distribution of the topological phase and the topological edge modes could be intuited because the two interfaces have equal scattering strengths, it is not so simple when the interfaces are not equivalent. Physically such a situation could be engineered by forming interfaces of two different types of magnetic atoms. For example, interfaces formed of iron and cobalt atoms have been shown to produce distinct electronic structures \cite{nadj-perge_observation_2014,ruby_end_2015,feldman_highresolution_2017,ruby_exploring_2017}. To explore this type of situation, we repeat in Fig.~\ref{fig:top-ham-invariant-asymmetric-interfaces} the display of data as in Fig.~\ref{fig:symmetric-interface-results}, except we set $V_{m,2}=1.5V_{m,1}$.

We see similar behaviour to the symmetric case as $V_{m,1}$ is increased, with the global winding number shown in Fig.~\ref{fig:top-ham-invariant-asymmetric-interfaces} (a) transitioning from a trivial phase to $W=1$, to $W=2$, and then back. From the local invariant $W(y)$ shown in panel (b) we see that as before, the $W=2$ phase is associated with two separate topological regions around each interface. However, the two $W=1$ regions shown have different local structures, with the low $V_{m,1}$ region having a non-trivial region between the interfaces, but weighted towards the interface at $y_2=-R/2$, and the higher $V_{m,1}$ region having a topological region only around the interface at $y_1=R/2$. This suggests two different local structures, with the former being a topological phase shared between the interfaces and the latter being localised entirely to one interface. Panels (c) and (d) show again the significance of the zeros of the Green's functions for defining the regions of the local structure.

All these results underline the usefulness of the combination of the global topological Hamiltonian
$\mathbf{H}^\text{top}(k_x)$ for the topological classification and the local topological Hamiltonian $H^\text{top}(k_x,y)$ for the resolution of the spatial extent of the topological regions.


\section{Three Interfaces}
\label{sec:three_int}

\begin{figure*}
	\centering
	\includegraphics[width=\textwidth]{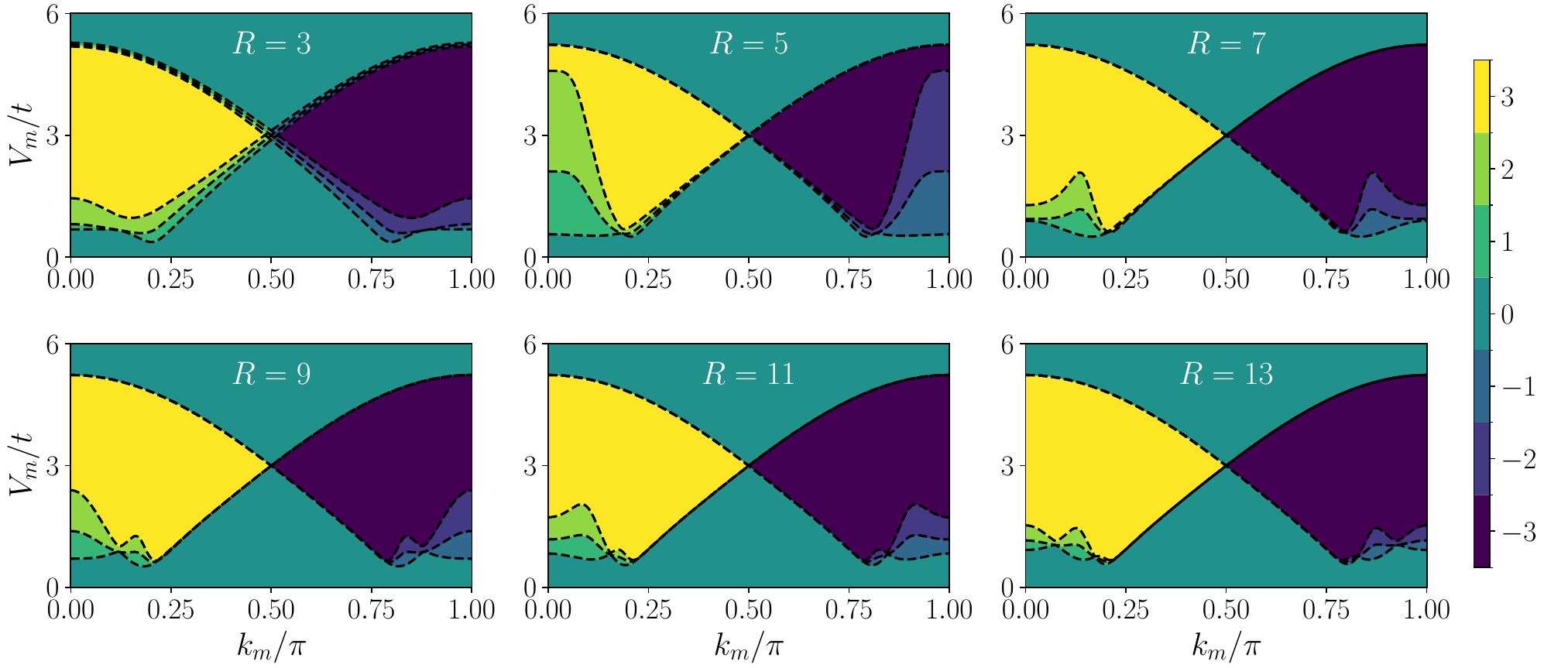}
	\caption{%
		Topological phase diagrams showing the winding number $W$ of the model defined in Eq.~\eqref{two-interface-model} with three identical interfaces ($N=3$) at positions $y_1=-R, y_2=0, y_2=R$, for $\Delta=0.1t$, $\mu=-3.6t$, $V_{m,1}=V_{m,2}=V_{m,3}=V_m$, plotted for various values of the interface distance $R$, given in units of the lattice spacing $a=1$. Black dashed lines show the analytical phase boundaries obtained in Appendix~\ref{app:three_interfaces}. Topological phases with $W=\pm 1, \pm 2, \pm 3$ are present, with $W=\pm 3$ taking up the largest volume, and the size of the other topological phases generally reducing with increasing separation $R$. The transitions depend non-linearly on the hybridisation between the interfaces though and, similarly to Fig.~\ref{fig:symmetric-two-interface-phase-diagram}, there is a large increase of the $W=\pm 1, \pm 2$ phase areas when $R$ increases from $3$ to $5$.}
	\label{fig:three-interface-phase-diagram}
\end{figure*}
\begin{figure*}
	\centering
	\includegraphics[width=\textwidth]{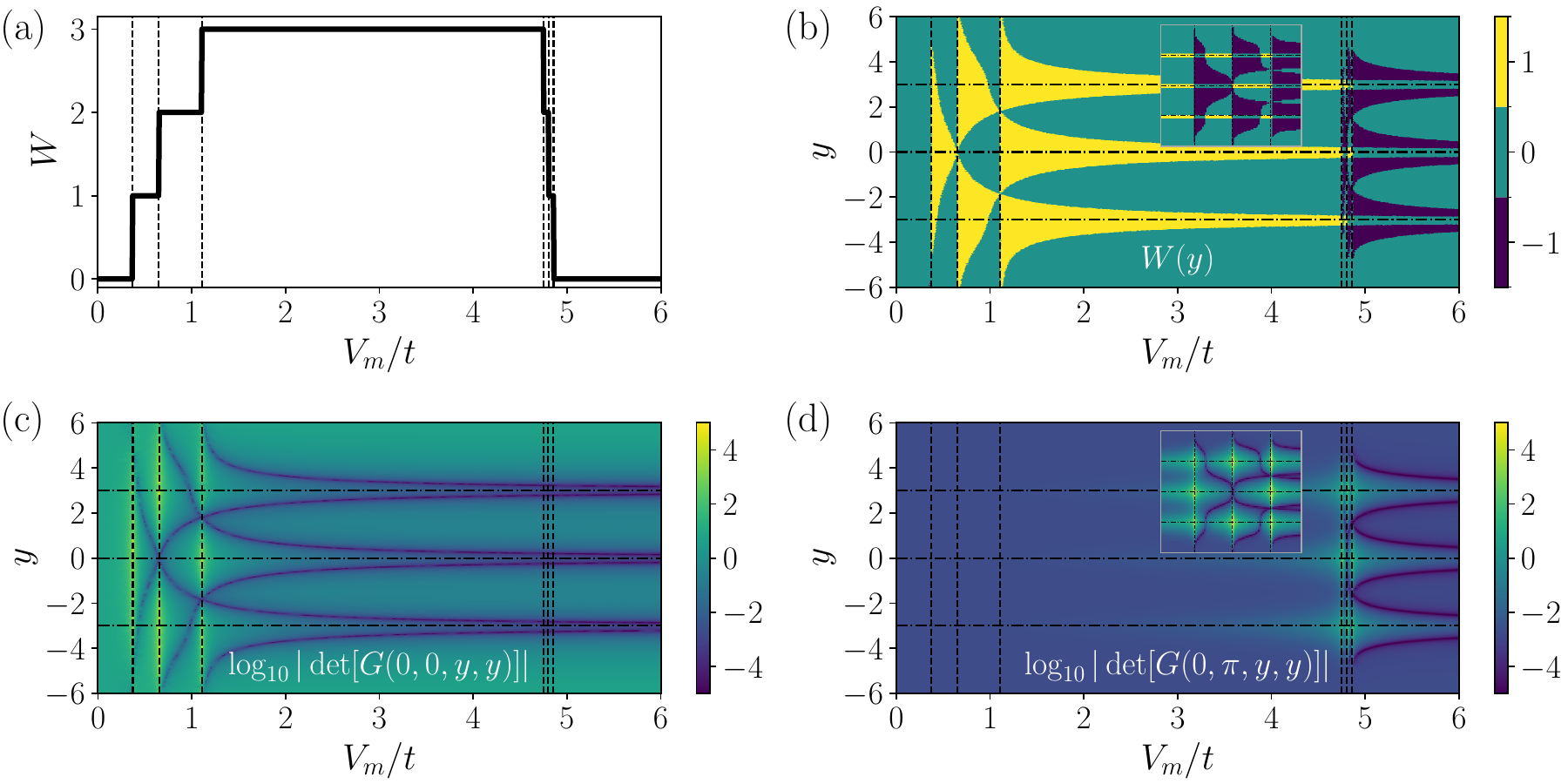}
	\caption{
		Global and local invariants of three interfaces at positions $y_{1,2,3}$ with parameters
		as in Fig.~\ref{fig:symmetric-interface-results}, with equal scattering strengths $V_m$ and spiral windings $k_m$.
		(a) Global invariant $W$ as a function of $V_m$. Vertical dashed lines in all panels show the transitions between the phases $W=0,1,2,3$.
		(b) Spatial resolution of the topological phases through the local invariant $W(y)$, obtained from $H^\text{top}(k_x,y)$, marking the spatial spread of the topologically non-trivial regions about the interfaces. The $W=3$ phase shows decoupled, independent interfaces, whereas the $W=1,2$ phases display a spread of the topological structure over all interfaces.
		Panels (c,d) with $\log_{10}|\det[G(\omega=0,k_x,y,y)]|$ for $k_x=0,\pi$, respectively, and $G=G^{(3)}$ show again that the zeros of the Green's function controls the local $y$ dependent topological phase boundaries.
		The insets show a zoom on the global transition region at larger $V_m$.}
	\label{fig:three-interface-local-invariant}
\end{figure*}

The practicality of the global and local topological invariants becomes even more pronounced when going beyond two interfaces. This remains trackable numerically but generally does no longer allow for an analytic treatment. Analytic results for the phase diagram remain possible for special cases though, and as an example we consider a three-interface model with equally spaced interfaces and equal scattering strengths. This provides us with a quantitative check of the applicability of the method beyond two interfaces, and show how a more intricate spread of the local topological structure in the phases with $W=1,2$ is picked up by $W(y)$.

To this end, we consider again the Hamiltonian in Eq.~\eqref{two-interface-model} for $N=3$ interfaces placed at positions $y_1 = -R, y_2 = 0$, and $y_3 = R$, with equal scattering strengths $V_{m,j} = V_m$ for $j=1,2,3$.
Due the presence of an inversion symmetry about the central interface, the 6 induced interface bands split into two sets, 4 that are even about $y=0$ and 2 that are odd. The wavefunctions of the even bands are a mix of modes localised to the central interface and an even mix of the other two interfaces. For the odd bands, the wavefunction have equal weight on the interfaces at $y=\pm R$ with opposite phase and zero weight on the central interface. For this system, it is possible to obtain analytic results for the topological phase boundaries through the zeros and poles of the block matrix $\mathbf{T}$ in the same way as for the two-interface model. The resulting critical interaction strengths $V_m^*$ for the even and odd bands are reported in Appendix~\ref{app:three_interfaces}. For the odd bands the critical strengths for band closures are given by the compact expression
\begin{equation}
	\label{three-interface-odd-critical-scattering}
	V_{m,k_x,\pm}^{*odd}
	=
	\pm\frac{V_{m,k_x}^{*(1)}}{\sqrt{\left(1-z_1^{2|R|}\right)\left(1-z_2^{2|R|}\right)}},
\end{equation}
which is the same as one of the sets of phase boundaries given in Eq.~(\ref{two-interface-model}) but with twice the separation. By symmetry considerations, this matches thus the result from the two-interface model. The impact of three interfaces becomes instead evident from the closures of the even bands. The critical scattering strengths are reported in Appendix~\ref{app:three_interfaces}, but they take lengthy, not very intuitive forms that we find impractical to display in the main text. Instead we show them in the resulting phase diagram in Fig.~\ref{fig:three-interface-phase-diagram}. The structure is similar to that of Fig.~\ref{fig:symmetric-two-interface-phase-diagram}, now with phases emerging with winding numbers $W=\pm 1, \pm 2, \pm 3$. As expected the phase boundaries approach the single-interface values as the separation between the interfaces are increased, but there remains a sufficient range with $W=\pm 1, \pm 2$ where the interfaces are strongly coupled. To see their structure, in Fig.~\ref{fig:three-interface-local-invariant}, we plot the comparison of global versus local invariant of the model for a separation $R=3$ and $k_m=k_F$. As in the case of two interfaces, the $W=3$ phase is associated with separate non-trivial regions surrounding each interface, such that each interface can be interpreted as hosting an individual non-trivial phase. The $W=1,2$ phases show instead the non-trivial local structure from coupled interfaces.
The $W=1$ phase produces a single non-trivial region centred on the middle interface, but with significant extent over the other two interfaces, similarly to the spread over two interfaces in Fig.~\ref{fig:symmetric-interface-results}. For the $W=2$ phase all three interfaces remain strongly coupled. Since the interfaces are identical, the local topological invariant has to remain symmetric about $y=0$. However, we see in panel (b) that $W(y)$ picks up only topological ranges about the upper and lower interfaces, whereas it marks a topologically trivial region around the central interface at $y=0$. This provides thus an example where a purely local probe at the central interface is completely unable to recognise the topological information that is only correctly captured by the global invariant. Panels (c) and (d) again illustrate the role of the Green's function zeros in this behaviour.


\section{Conclusion}
\label{sec:conclusions}

In this paper we have investigated the conditions under which the topological properties emerging at interfaces in a mixed dimensional system can be treated as separate for each interface or not. Key in determining at what closeness two interfaces require a joint, nonlocal topological characterisation are not the decay lengths of in-gap modes but their nodes, which manifest themselves in zeros of the Green's functions. If interfaces are beyond the range of the zeros, they can be classified individually by the local topological Hamiltonian, $H^\text{top}(k_x,y)$ whose position coordinate $y$ has been tuned to the position of the interface. If the interfaces lie within the range of the first zero, they need to be considered topologically as one entity. This defines the precise role of the Green's function zeros in the interface's topological phase transitions. We have shown in the latter case that their classification can then be done through a block topological Hamiltonian $\mathbf{H}^\text{top}(k_x)$, indexed by the interface positions $y_1,\dots,y_N$, and obtained from the Green's function blocks $\mathbf{G}_{j,j'} = G^{(N)}(0,k_x,y_j,y_{j'})$ connecting these positions.
It should be noted though that the validity of $\mathbf{H}^\text{top}(k_x)$ for the topological classification is the same as formulated for the single-interface topological Hamiltonian \cite{mullineauxsanders_topological_2024}. It relies on the block matrix of the unperturbed bulk Green's functions, $\mathbf{g}_{j,j'} = g(0,k_x,y_j-y_{j'})$, being nonsingular and topologically trivial. If this is the case, all the singular behaviour of $\mathbf{H}^\text{top}(k_x)$ is due only to interface scattering and interference between interfaces, which allows for the correct tracking of the topological phase transitions.

While $\mathbf{H}^\text{top}$ captures the global classification it does not provide information about where in space the relevant physical properties are located. Since the crucial role arises from the zeros of the Green's function, we propose to use the spatial dependence of $G^{(N)}(0,k_x,y,y)$ to provide this local information, and in particular to use the topological invariants derived from the local topological Hamiltonian $H^\text{top}(k_x,y) = - [G^{(N)}(0,k_x,y,y)]^{-1}$ for this purpose. The latter defines spatial regions, limited either by a zero or a pole, between which we expect a concentration of the weight that adds to the global topological invariant of $\mathbf{H}^\text{top}$, and hence provides the qualitative distinction between interfaces that can be considered as independent and interfaces that are coupled.

Through the examples of two and three spiral magnetic interfaces embedded in a conventional two-dimensional superconductor, we could illustrate the accuracy of the global classification and the usefulness of the local topological Hamiltonian for resolving the local topological structure. The local resolution is particularly insightful when the topological invariant $W$ is nonzero but smaller than the maximum magnitude $N$ allowed from $N$ independent interfaces, and it then shows how the relevant in-gap states carry the topological structure between the interfaces. On the other hand, this situation shows also that the local topological Hamiltonian as a topological marker alone would produce a false topological classification of the individual interfaces. While in these examples we made some simplifying assumptions such as identical interfaces so that we could provide clearer interpretations, we emphasise that the approach to the classification is applicable in general.

The work presented in this paper is theoretical, and all results are reproducible with the information given. No data were produced, and supporting research data are not required. No artificial intelligence tools were used in this work and in the preparation of this paper.


\section*{Acknowledgements}
We acknowledge helpful discussions with A. Black-Schaffer and B. Lovett.
HMS acknowledges studentship funding from EPSRC under Grant No.EP/W524505/1.


\appendix


\section{Critical Scattering Strengths of the Symmetric Two-Interface Model}
\label{app:critical-scattering-strength}

We derive the condition for a topological phase transition for a model two spiral magnetic interfaces with equal scattering strength and spiral pitch, separated by a distance $R$. From Eq.~\eqref{F-matrix-pole-condition}, the condition for a gap closure of the model is
\begin{align}
	&\det\bigl\{\bigl[F(0,k_x)\bigr]^{-1}\bigr\}
	=
	\det\Bigl[\mathbb{I}-g(0,k_x,-R)T^{(1)}(0,k_x)
\nonumber\\
	&\times g(0,k_x,R)T^{(1)}(0,k_x)\Bigr]
	= 0,
	\label{Appendix-f-matrix-pole}
\end{align}
where $T^{(1)}(\omega,k_x)=H_{V}\left[\mathbb{I}-g(\omega,k_x,y=0)H_{V}\right]^{-1}$ is the single interface $T$-matrix. In the latter equation, we have used the fact that the two interfaces have the same scattering Hamiltonian and for an inversion symmetric $s$-wave superconductor, $g(\omega,k_x,y)=g(\omega,k_x,-y)$ so the $T$ and $F$ matrices for each interface are equal. For the given model, $H_V$ is invertible and we shall write
$T^{(1)}(\omega,k_x)=\left[H_{V}^{-1}-g(\omega,k_x,y=0)\right]^{-1}$.
We can then simplify Eq.~\eqref{Appendix-f-matrix-pole}, by factoring one of the $T$-matrices, which removes the need to invert the Green's function on two times. This produces
\begin{align}
	0
	&=
	\det\bigl[T^{(1)}(0,k_x)\bigr]
	\det\bigl[H_V^{-1}-g(0,k_x,0)
\nonumber\\
	&\quad
	-g(0,k_x,-R)T^{(1)}(0,k_x)g(0,k_x,R)\bigr]
\nonumber\\
	&=
	\det\bigl[T^{(1)}(0,k_x)\bigr]
	\det\bigl\{\bigr[T^{(2)}(0,k_x)\bigl]^{-1}\bigr\},
	\label{Appendix-f-matrix-pole-1}
\end{align}
where in the last line identified the two interface $T$-matrix, $T^{(2)}$, from Eq.~(\ref{eq:Tj}).
From Eq.~\eqref{eq:T-block} we see that that $\det\bigl[T^{(1)}(0,k_x)\bigr]$ can be cancelled out with the other $T^{(1)}$ matrices in the block matrix $\mathbf{T}$ such that the condition of gap closure solely becomes
\begin{equation}
	\det\bigl\{\bigr[T^{(2)}(0,k_x)\bigl]^{-1}\bigr\} = 0.
	\label{Appendix-f-matrix-pole-2}
\end{equation}
As the total Hamiltonian is chiral symmetric, so are the $T^{(1)}$ and $T^{(2)}$ matrices \cite{mullineauxsanders_topological_2024}. Focusing on $T^({2)}$, we can thus simplify its determinant by writing $T^{(2)}$ in the eigenbasis of the chiral symmetry operator, which for the spiral magnetic interface model is given by $\mathcal{C}=\tau^y\sigma^x$. The transformation to the eigenbasis of this operator is done via the unitary transform
\begin{equation}
	U
	=
	\frac{1}{\sqrt{2}}
	\begin{pmatrix}
		1 & 0 & 1 & 0 \\
		0 & i & 0 & i \\
		0 &-1 & 0 & 1 \\
		i & 0 &-i & 0
	\end{pmatrix}.
\end{equation}
Acting this on $T^{(2)}$, we obtain
\begin{equation}
\label{Appendix:two-interface-T-matrix-chiral-decomposition}
	T^{(2)}(0,k_x)
	=
	\begin{pmatrix}
		0 & \tilde{T}^{(2)}(0,k_x) \\
		\bigl[\tilde{T}^{(2)}(0,k_x)\bigr]^\dagger & 0
	\end{pmatrix},
\end{equation}
where we define $\tilde{T}^{(2)}(0,k_x)$ as the chiral decomposition of $T^{(2)}$.
As $k_x$ is fixed and $\omega=0$, we shall suppress these labels in the following, and
let $g(y)$ be the shorthand for $g(0,k_x,y)$.

To further express $\tilde{T}^{(2)}$ we require the chiral decompositions of the scattering Hamiltonian, the substrate Green's function, and the single-interface $T$-matrix.
The scattering Hamiltonian reads
\begin{equation}
	H_V
	=
	\begin{pmatrix}
		0 & \tilde{H}_V \\
		\tilde{H}_V^\dagger & 0
	\end{pmatrix},
\end{equation}
with the chiral decompositions
\begin{equation}
	\tilde{H}_V=\begin{pmatrix}
		0 & -iV_m\\
		iV_m & 0
	\end{pmatrix}.
\end{equation}
The substrate Green's function becomes in turn in this basis
\begin{equation}
	g(y)
	=
	\begin{pmatrix}
		0 & \tilde{g}(y)\\
		\tilde{g}^\dagger(y)&0
	\end{pmatrix},
\end{equation}
where the chiral decomposition is
\begin{equation}
	\label{appendix-g-chiral-decomposition}
	\tilde{g}(y)
	=
	\begin{pmatrix}
		g^{\uparrow}_{pp}(y)-ig_{ph}^\uparrow(y) & 0 \\
		0 & g^{\downarrow}_{pp}(y)-ig_{ph}^\downarrow(y)
	\end{pmatrix}.
\end{equation}
Here the Green's function elements are
\begin{equation}
	\label{appendix-gpp}
	g^\sigma_{pp}
	=
	\frac{i\tilde{\Delta}\xi_{+}}{t(z_1-z_2)},
\end{equation}
for the particle-particle component, and
\begin{equation}
	\label{appendix-gph}
	g^\sigma_{ph}
	=
	\frac{\tilde{\Delta}\xi_i}{t(z_1-z_2)},
\end{equation}
for the particle-hole component,
where the functions $\xi_\pm$ and $z_i$ are defined in Eqs.~\eqref{pole-definition} and \eqref{xi-function-definition}.
Finally, the single-interface $T$-matrix can be transformed to
\begin{equation}
	T^{(1)}(0,k_x)
	=
	\begin{pmatrix}
		0 & \tilde{T}^{(1)}\\
		\tilde{T}^{(1)\dagger}&0
	\end{pmatrix},
\end{equation}
with the chiral decomposition
\begin{align}
	\tilde{T}^{(1)}
	&=
	\bigl[\tilde{H}_V^{-1} - \tilde{g}(0)\bigr]^{-1}
\nonumber\\
	&=
	\frac{1}{-V_m^{-2}+\bigl[g^{\uparrow}_{pp}(0)- i g_{ph}^\uparrow(0)\bigr]
	\bigl[g^{\downarrow}_{pp}(0) - i g_{ph}^\downarrow(0)\bigr]}
\nonumber\\
	&\times
	\begin{pmatrix}
		-g^{\downarrow}_{pp}(0) + i g_{ph}^\downarrow(0) & i V_m^{-1} \\
		-iV_m^{-1} & -g^{\uparrow}_{pp}(0) + ig_{ph}^\uparrow(0)
	\end{pmatrix}.
	\label{appendix-T-chiral-decomposition}
\end{align}
From combining Eq.~\eqref{Appendix:two-interface-T-matrix-chiral-decomposition} with Eq.~\eqref{appendix-g-chiral-decomposition} and Eq.~\eqref{appendix-T-chiral-decomposition}, the condition of the gap
closure becomes
\begin{align}
	&
	0
	=
	-i\det\bigl\{[\tilde{T}^{(2)}]^{-1}\bigr\}
\nonumber\\
	&=
	\frac{1}{[g^\uparrow_{pp}(0)-ig^\uparrow_{ph}(0)][g^\downarrow_{pp}(0)-ig^\downarrow_{ph}(0)]-V_m^{-2}}
\nonumber\\
	&
	\times
	\Bigl\{
		-V_m^{-2}
		+
		\bigl[g_{pp}^\uparrow(0)-ig_{ph}^\uparrow(0)-g_{pp}^\uparrow(R)+ig_{ph}^\uparrow(R)\bigr]
\nonumber\\
	&\qquad
		\times
		\bigl[g_{pp}^\downarrow(0)-ig_{ph}^\downarrow(0)-g_{pp}^\downarrow(R)+ig_{ph}^\downarrow(R)\bigr]
	\Bigr\}
\nonumber\\
	&
	\times
	\Bigl\{
		-V_m^{-2}
		+
		\bigl[g_{pp}^\uparrow(0)-ig_{ph}^\uparrow(0)+g_{pp}^\uparrow(R)-ig_{ph}^\uparrow(R)\bigr]
\nonumber\\
	&\qquad
		\times
		\bigl[g_{pp}^\downarrow(0)-ig_{ph}^\downarrow(0)+g_{pp}^\downarrow(R)-ig_{ph}^\downarrow(R)\bigr]
	\Bigr\}.
\end{align}
The denominator does not diverge assuming $V_m\neq0$ and so cannot cause a zero of the determinant.
We can therefore disregard. The numerator is the product of the following two factors,
\begin{align}
	0
	&=
	-V_m^{-2}
	+
	\bigl[g_{pp}^\uparrow(0)\pm g^\uparrow_{pp}(R)\bigr]
	\bigl[g_{pp}^\downarrow(0)\pm g^\downarrow_{pp}(R)\bigr]
\nonumber\\
	&
	-
	\bigl[g^\uparrow_{ph}(0)\pm g^\uparrow_{ph}(R)\bigr]
	\bigl[g^\downarrow_{ph}(0)\pm g^\downarrow_{ph}(R)\bigr]
\nonumber\\
	&
	-i
	\Bigl\{
		\bigl[g^\uparrow_{ph}(0)\pm g^\uparrow_{ph}(R)\bigr]
		\bigl[g_{pp}^\downarrow(0)\pm g^\downarrow_{pp}(R)\bigr]
\nonumber\\
	&
		+
		\bigl[g_{pp}^\uparrow(0)\pm g^\uparrow_{pp}(R)\bigr]
		\bigl[g^\downarrow_{ph}(0)\pm g^\downarrow_{ph}(R)\bigr]
	\Bigr\},
	\label{eq:two-interface-critical-scattering-product}
\end{align}
where we have grouped real and imaginary terms. As the Green's function elements at $\omega=0$ are real, we can solve either equation by individually solving for the real and imaginary parts being zero.
For $k_m\neq n\pi$, $n\in\mathbb{Z}$, the imaginary part is zero when $k_x=0,\pi$ as then $g_{pp}^\uparrow(y)=g_{pp}^\downarrow(y)$ and $g_{ph}^\uparrow(y)=-g_{ph}^\downarrow(y)$. Substituting this into the real part, the condition for a gap closure becomes
\begin{align}
	V_m
	&=
	V^*_{m,k_x,\pm_1,\pm_2}
	\defeq
	\pm_1
	\Bigl\{
		\bigr[g_{pp}(k_x,0)\pm_2 g_{pp}(k_x,R) \bigr]^2
\nonumber\\
	&
		+
		\bigl[g_{ph}(k_x,0) \pm_2 g_{ph}(k_x,R) \bigr]^2
	\Bigl\}^{-1/2},
	\label{appendix-two-interface-critical-scattering}
\end{align}
where $k_x=0,\pi$, and $\pm_{1}, \pm_{2}$ are independently chosen signs.

The single interface phase boundaries are recovered by taking $R\rightarrow\infty$ which, as the substrate is gapped and $\lim_{R\rightarrow\infty}g(R)=0$, are as derived in Ref.~\citenum{mullineauxsanders_topological_2024}\begin{equation}
	V_{m,k_x,\pm}^{*(1)}
	=
	\pm
	\frac{1}{\sqrt{g_{pp}^2(k_x,0)+g_{ph}^2(k_x,0)}}.
\end{equation}
This expression can be evaluated to be
\begin{align}
	V_{m,k_x,\pm}^{*(1)}
	&=
	\pm
	\Bigl\{
		\Delta^4
		+
		2\Delta^2
		\bigl[
			\bigl(\mu+2t\cos(k_x+k_m)\bigr)^2
			+
			4 t^2
		\bigr]
\nonumber\\
	&
		+
		\bigl[
			\bigl(\mu+2t\cos(k_x+k_m)\bigr)^2
			-
			4 t^2
		\bigr]^2
	\Bigr\}^{1/4}.
	\label{app:V*(1)}
\end{align}
Examining the form of the Green's function elements in Eqs.~\eqref{appendix-gpp} and \eqref{appendix-gph}, we see that they can be written as
\begin{gather}
	g_{pp}(y) = i(\Lambda z_1^{|y|}-\Lambda^* z_2^{|y|}),
\end{gather}
and
\begin{gather}
	g_{ph}(y) = \Lambda z_1^{|y|}+\Lambda^* z_2^{|y|},
\end{gather}
where
\begin{gather}
	\Lambda=\frac{\Delta z_1}{(z_1-z_2)(z_1-z_3)(z_1-z_4)},
\end{gather}
for $z_{1,2,3,4}$ defined in Eq.~\eqref{eq:def_z_1234}.
With these definitions, the single interface critical scattering strengths can be written as $V_{m,k_x,\pm}^{*(1)}=\pm 1/2|\Lambda|$. Substituting these definitions in to Eq.~\eqref{appendix-two-interface-critical-scattering}, the critical scattering strength for two interfaces can be written as
\begin{align}
	V^*_{m,k_x,\pm_1,\pm_2}
	&=
	\pm_1
	\frac{1}{\sqrt{4|\Lambda|^2(1\pm_2z_1^{|R|})(1\pm_2z_2^{|R|})}}
\nonumber\\
	&=
	\frac{V_{m,k_x,\pm_1}^{*(1)}}{\sqrt{(1\pm_2z_1^{|R|})(1\pm_2z_2^{|R|})}},
\label{Appendix:two-interface-critical-scattering-evaluated}
\end{align}
giving Eq.~(\ref{symmetric-critical-scattering}) in the main text.


\section{Single Interface Green's Function Zeros}
\label{app:single_zeros}

We determine the value of the magnetic scattering strength $V_m$ required to induce a zero in the single-interface Green's function at a distance $y$ away from the interface, $\det[G^{(1)}(\omega=0,k_x,y,y)]=0$. Such zeros act like fictitious phase boundaries of the two-interface Green's function when $y$ is tuned to the position of one of the interfaces. To obtain the appropriate strength of $V_m$ we again start from the chiral decomposition of the Green's function, at $\omega=0$ and $y'=y$,
\begin{equation}
	G^{(1)}(0,k_x,y,y) =
	\begin{pmatrix}
		0 & \tilde{G}^{(1)}(0,k_x,y,y) \\ [\tilde{G}^{(1)}(\omega,k_x,y,y')]^\dagger & 0
	\end{pmatrix},
\end{equation}
and the chiral decompositions can be evaluated through
\begin{equation}
	\tilde{G}^{(1)}(0,k_x,y,y)
	=
	\tilde{g}(0)
	+
	\tilde{g}(y) \tilde{T}^{(1),\dagger} \tilde{g}(y),
\end{equation}
where $\tilde{g}$ and $\tilde{T}$ are defined in Eqs.~\eqref{appendix-g-chiral-decomposition} and \eqref{appendix-T-chiral-decomposition}, we have dropped the $\omega=0,k_x$ labels, and we used the fact that $g(y)=g(-y)$. As the total Green's function is chiral symmetric, it has zero determinant when its chiral decompositions have zero determinant. This leads to the condition
\begin{align}
	&0
	=
	\frac{-[g_{pp}^\uparrow(0)-ig_{ph}^\uparrow(0)]
	       [g_{pp}^\downarrow(0)-ig_{ph}^\downarrow(0)]
		}{
		  V_m^2 [g_{pp}^\uparrow(0)-ig_{ph}^\uparrow(0)] [g_{pp}^\downarrow(0)-ig_{ph}^\downarrow(0)]-1
		}
\nonumber\\
	&
	+
	\bigl\{
		[g_{pp}^\uparrow(0)-ig_{ph}^\uparrow(0)]^2
		-
		[g_{pp}^\uparrow(y)-ig_{ph}^\uparrow(y)]^2
	\bigr\}
\nonumber\\
	&
	\times
	\frac{\bigl\{
			[g_{pp}^\downarrow(0)-ig_{ph}^\downarrow(0)]^2
			-
			[g_{pp}^\downarrow(y)-ig_{ph}^\downarrow(y)]^2
		  \bigr\}
		}{
			[g_{pp}^\uparrow(0)-ig_{ph}^\uparrow(0)]
			[g_{pp}^\downarrow(0)-ig_{ph}^\downarrow(0)]
			-
			V_m^{-2}
		}.
\end{align}
The denominator can be dropped as it cannot diverge and cause a zero, because the substrate is gapped at $\omega=0$.
The condition for a zero thus becomes
\begin{align}
	&0
	=
	-
	V_m^{-2}
	[g_{pp}^\uparrow(0)-ig_{ph}^\uparrow(0)]
	[g_{pp}^\downarrow(0)-ig_{ph}^\downarrow(0)]
\nonumber\\
	&
	+
	\bigl\{
		[g_{pp}^\uparrow(0)-ig_{ph}^\uparrow(0)]^2
		-
		[g_{pp}^\uparrow(y)-ig_{ph}^\uparrow(y)]^2
	\bigr\}
\nonumber\\
	&
	\times
	\bigl\{
		[g_{pp}^\downarrow(0)-ig_{ph}^\downarrow(0)]^2
		-
		[g_{pp}^\downarrow(y)-ig_{ph}^\downarrow(y)]^2
	\bigr\}.
\end{align}
The imaginary part of the above is again zero when $k_x=0,\pi$, leaving us with the critical scattering strengths
\begin{align}
	&V^{**}_{m,\pm,k_x}(y)
	=
	\pm
	\bigl[g_{pp}^2(0)+g_{ph}^2(0)\bigr]^{\frac{1}{2}}
\nonumber\\
	&\times
	\bigl\{
		\bigl[g_{pp}(0)+g_{pp}(y)\bigr]^2
		+
		\bigl[g_{ph}(0)+g_{ph}(y)\bigr]^2
	\bigr\}^{-\frac{1}{2}}
\nonumber\\
	&\times
	\bigl\{
		\bigl[g_{pp}(0)-g_{pp}(y)\bigr]^2
		+
		\bigl[g_{ph}(0)-g_{ph}(y)\bigr]^2
	\bigr\}^{-\frac{1}{2}},
	\label{ch3:single-interface-zeros}
\end{align}
where $k_x=0,\pi$. We see that this can be written as
\begin{equation}
	V^{**}_{m,\pm,k_x}(y)
	=
	\pm\frac{V^*_{m,k_x,\pm,+}V^*_{m,k_x,\pm,-}}{V_{m,k_x,+}^{*(1)}},
\end{equation}
which applies to general $y$ if we let $R \to y$ in $V^*_{m,k_x,\pm_1,\pm_2}$,
leading through Eq.~\eqref{Appendix:two-interface-critical-scattering-evaluated} to
\begin{equation}
	V^{**}_{m,\pm,k_x}(y)
	=
	\frac{V_{m,k_x,\pm}^{*(1)}}{\sqrt{(1-z_1^{2|y|})(1-z_2^{2|y|})}}.
\end{equation}
As $y \to \infty$ we see that $V_{m,\pm,k_x=0,\pi}^{**}\rightarrow V_{m,\pm,k_x=0,\pi}^{*}$, such that the zero covers the pole of the topological Hamiltonian, making the latter topologically trivial, as we would expect far from the impurity chain \cite{carroll_subgap_2021a}.

\section{Critical Scattering Strengths of the Three-Interface Model}
\label{app:three_interfaces}

We determine the critical scattering strengths marking the gap closures for the model with three spiral magnetic interfaces. The interface positions are placed along the lines passing through $y=\{-R,0,R\}$, and the scattering strengths are assumed to be equal, set to $V_m$.
The block $T$-matrix defined in Eq.~\eqref{eq:TN} contains with $N=3$ three blocks of $4 \times 4$ spin-Nambu degrees of freedom for each of the interface, and the gap closures are obtained from solving for
\begin{equation}
	\det\bigl\{\bigl[\mathbf{T}(0,k_x)\bigr]^{-1}\bigr\} = 0.
\end{equation}
Using the invertibility of $H_V$ and that for an inversion symmetric substrate $g(\omega,k_x,y) = g(\omega,k_x,-y)$, this condition is given by
\begin{equation}
	\label{three-interface-det-T}
	\det
	\begin{pmatrix}
			H_V^{-1}-g(0) & -g(R)           & -g(2R) \\
			-g(R)         & H_V^{-1} - g(0) & -g(R) \\
			-g(2R)        & -g(R)           & H_V^{-1}-g(0)
	\end{pmatrix}
	= 0,
\end{equation}
where as elsewhere we drop the fixed $\omega=0$ and $k_x$ labels and use $g(y) = g(0,k_x,y)$.
The model is inversion symmetric about the central interface and so the above equation can be simplified by transforming into the inversion symmetric basis using the unitary transform
\begin{equation}
	\tilde{U}
	=
	\frac{1}{\sqrt{2}}
	\begin{pmatrix}
		1 & 0 & 1 \\
		0 & 1 & 0\\
		1 & 0 &-1
	\end{pmatrix},
\end{equation}
which transforms Eq.~\eqref{three-interface-det-T} to
\begin{equation}
	\det
	\begin{pmatrix} \mathbf{T}_{even}^{-1}\\ & \mathbf{T}_{odd}^{-1} \end{pmatrix}
	=
	\det(\mathbf{T}_{even}^{-1})
	\det(\mathbf{T}_{odd}^{-1})
	= 0,
\end{equation}
with the $2 \times 2$ block matrix
\begin{equation}
	\mathbf{T}_{even}^{-1}
	=
	\begin{pmatrix}
		H_V^{-1}-[g(0)+g(2R)] & -\sqrt{2}g(R) \\
		-\sqrt{2} g(R)        & H_V^{-1}- g(0)
	\end{pmatrix}
\end{equation}
for the bands even under spatial inversion about $y=0$, and the $1 \times 1$ block matrix
\begin{equation}
	\mathbf{T}_{odd}^{-1}
	=
	\begin{pmatrix}
		H_V^{-1}-[g(0)-g(2R)]
	\end{pmatrix},
\end{equation}
for the bands odd under spatial inversion.
Due to the decoupling of even and odd blocks we can calculate the critical scatterings for each block individually.
The odd block simply describes a single interface with an effective local Green's function $g(0,k_x,0)-g(0,k_x,2R)$. Therefore its determinant matches one of the factors of Eq.~\eqref{eq:two-interface-critical-scattering-product} with $R \to 2R$, such that its critical scattering strength can be read off from Eq.~\eqref{appendix-two-interface-critical-scattering}, for the choices $\pm_1 = \pm$ and $\pm_2 = -$ and $R \to 2R$,
\begin{align}
	V^{*odd}_{m,k_x,\pm}
	=
	\pm
	\Bigl\{
		&\bigl[g_{pp}(k_x,0)-g_{pp}(k_x,2R)\bigr]^2
\nonumber\\
		+
		&\bigl[g_{ph}(k_x,0)-g_{ph}(k_x,2R)\bigr]^2
	\Bigr\}^{-1/2}.
\end{align}
This is hence exactly equal to the critical scattering strength of the odd sector of a model of two spiral magnetic interfaces separated by a distance $2R$.
From Eq.~\eqref{Appendix:two-interface-critical-scattering-evaluated} we then immediately see that
\begin{equation}
	V^{*odd}_{m,k_x,\pm}
	=
	\frac{V_{m,k_x,\pm}^{*(1)}}{\sqrt{(1-z_1^{2|R|})(1-z_2^{2|R|})}}.
\end{equation}
For the even blocks we use the identity
\begin{equation}
	\det
	\begin{pmatrix}
		A & B\\
		C & D
	\end{pmatrix}
	=
	\det(A-CD^{-1}B) \det(D),
\end{equation}
valid for invertible $D$ \cite{choi_almost_1988}, to obtain for $\det(\mathbf{T}_{even}^{-1})$
the expression
\begin{align}
	\det\Bigl\{
		H_V^{-1}
		- g(0)
		&- g(2R)
		- 2 g(R)
		\bigl[H_V^{-1}-g(0)\bigr]^{-1}
		g(R)
	\Bigr\}
\nonumber\\
	&
	\times
	\det\bigl[H_V^{-1}-g(0)\bigr]
	= 0.
\end{align}
The second factor is the determinant of the single interface $T$-matrix. It cannot cause a zero of $\det(\mathbf{T}^{-1}_{even})$ because if it vanishes, it causes a divergence in the other factor, and indeed it would violate the invertibility condition of the determinant identity above. Therefore the condition for a gap closure is given entirely by the vanishing of the first determinant factor,
\begin{align}
	\det\Bigl\{
		H_V^{-1}
		- g(0)
		&- g(2R)
		- 2 g(R)
		\bigl[H_V^{-1}-g(0)\bigr]^{-1}
		g(R)
	\Bigr\}
\nonumber\\
	&
	= 0.
	\label{even-sector-T-matrix-det}
\end{align}
As for the calculation of the phase boundaries of the two-interface model, this equation is best solved through the chiral decomposition of this matrix. We find that, as before, the imaginary part of Eq.~\eqref{even-sector-T-matrix-det} is zero when $k_x=0,\pi$, and the real part then evaluates to
\begin{equation}
	V_m^{-4} - \alpha_2(k_x) V_m^{-2}+ \alpha_0(k_x) = 0,
\end{equation}
where the coefficients are
\begin{align}
	\alpha_2(k_x)
	&=
	2 g^2_{pp}(0)
	+
	2 g^2_{ph}(0)
	+
	4 g^2_{pp}(R)
	+
	4 g^2_{ph}(R)
\nonumber\\
	&
	+
	g^2_{pp}(2R)
	+
	g^2_{ph}(2R)
\nonumber\\
	&
	+ 2 g_{pp}(0) g_{pp}(2R)
	+ 2 g_{ph}(0) g_{ph}(2R),
\end{align}
and
\begin{align}
	&\alpha_0(k_x)
	=
	  g^4_{pp}(0)
	+ g^4_{ph}(0)
	+ 4 g^4_{pp}(R)
	+ 4 g^4_{ph}(R)
\nonumber\\
	&
	+ 2 g^3_{pp}(0) g_{pp}(2R)
	+ 2 g^3_{ph}(0) g_{ph}(2R)
	+ 2 g^2_{pp}(0) g^2_{ph}(0)
\nonumber\\
	&
	- 4 g^2_{pp}(0) g^2_{pp}(R)
	- 4 g^2_{ph}(0) g^2_{ph}(R)
\nonumber\\
	&
	+ 4 g^2_{pp}(0) g^2_{ph}(R)
	+ 4 g^2_{ph}(0) g^2_{pp}(R)
\nonumber\\
	&
	+ g^2_{pp}(0) g^2_{pp}(2R)
	+ g^2_{ph}(0) g^2_{ph}(2R)
\nonumber\\
	&
	+ g^2_{pp}(0) g^2_{ph}(2R)
	+ g^2_{ph}(0) g^2_{pp}(2R)
\nonumber\\
	&
	+ 8 g^2_{pp}(R) g^2_{ph}(R)
\nonumber\\
	&
	+ 2 g^2_{pp}(0) g_{ph}(0) g_{ph}(2R)
	+ 2 g_{pp}(0) g^2_{ph}(0) g_{pp}(2R)
\nonumber\\
	&
	- 4 g_{pp}(0) g^2_{pp}(R) g_{pp}(2R)
	- 4 g_{ph}(0) g^2_{ph}(R) g_{ph}(2R)
\nonumber\\
	&
	+ 4 g_{pp}(0) g^2_{ph}(R) g_{pp}(2R)
	+ 4 g_{ph}(0) g^2_{pp}(R) g_{ph}(2R)
\nonumber\\
	&
	- 16 g_{pp}(0) g_{ph}(0) g_{pp}(R) g_{ph}(R)
\nonumber\\
	&
	- 8 g_{pp}(0) g_{pp}(R) g_{ph}(R) g_{ph}(2R)
\nonumber\\
	&
	- 8 g_{ph}(0) g_{pp}(R) g_{ph}(R) g_{pp}(2R),
\end{align}
with $k_x = 0,\pi$ and $g_{ij}(y) = [g(\omega=0,k_x,y)]_{ij}$ for $i,j \in \{p,h\}$.
With these coefficients, the critical scattering strengths of the even block are
\begin{equation}
	V^{*even}_{m,k_x,\pm_1,\pm_2}
	= \pm_1 \sqrt{\frac{2}{\alpha_2(k_x) \pm_1 \sqrt{\alpha_2^2(k_x)-4\alpha_0(k_x)}}},
\end{equation}
for independent signs $\pm_1, \pm_2$ and $k_x = 0,\pi$.



\begin{thebibliography}{56}%
	\makeatletter
	\providecommand \@ifxundefined [1]{%
		\@ifx{#1\undefined}
	}%
	\providecommand \@ifnum [1]{%
		\ifnum #1\expandafter \@firstoftwo
		\else \expandafter \@secondoftwo
		\fi
	}%
	\providecommand \@ifx [1]{%
		\ifx #1\expandafter \@firstoftwo
		\else \expandafter \@secondoftwo
		\fi
	}%
	\providecommand \natexlab [1]{#1}%
	\providecommand \enquote  [1]{``#1''}%
	\providecommand \bibnamefont  [1]{#1}%
	\providecommand \bibfnamefont [1]{#1}%
	\providecommand \citenamefont [1]{#1}%
	\providecommand \href@noop [0]{\@secondoftwo}%
	\providecommand \href [0]{\begingroup \@sanitize@url \@href}%
	\providecommand \@href[1]{\@@startlink{#1}\@@href}%
	\providecommand \@@href[1]{\endgroup#1\@@endlink}%
	\providecommand \@sanitize@url [0]{\catcode `\\12\catcode `\$12\catcode
		`\&12\catcode `\#12\catcode `\^12\catcode `\_12\catcode `\%12\relax}%
	\providecommand \@@startlink[1]{}%
	\providecommand \@@endlink[0]{}%
	\providecommand \url  [0]{\begingroup\@sanitize@url \@url }%
	\providecommand \@url [1]{\endgroup\@href {#1}{\urlprefix }}%
	\providecommand \urlprefix  [0]{URL }%
	\providecommand \Eprint [0]{\href }%
	\providecommand \doibase [0]{https://doi.org/}%
	\providecommand \selectlanguage [0]{\@gobble}%
	\providecommand \bibinfo  [0]{\@secondoftwo}%
	\providecommand \bibfield  [0]{\@secondoftwo}%
	\providecommand \translation [1]{[#1]}%
	\providecommand \BibitemOpen [0]{}%
	\providecommand \bibitemStop [0]{}%
	\providecommand \bibitemNoStop [0]{.\EOS\space}%
	\providecommand \EOS [0]{\spacefactor3000\relax}%
	\providecommand \BibitemShut  [1]{\csname bibitem#1\endcsname}%
	\let\auto@bib@innerbib\@empty
	\bibitem [{\citenamefont {{Nadj-Perge}}\ \emph {et~al.}(2013)\citenamefont
		{{Nadj-Perge}}, \citenamefont {Drozdov}, \citenamefont {Bernevig},\ and\
		\citenamefont {Yazdani}}]{nadj-perge_proposal_2013}%
	\BibitemOpen
	\bibfield  {author} {\bibinfo {author} {\bibfnamefont {S.}~\bibnamefont
			{{Nadj-Perge}}}, \bibinfo {author} {\bibfnamefont {I.~K.}\ \bibnamefont
			{Drozdov}}, \bibinfo {author} {\bibfnamefont {B.~A.}\ \bibnamefont
			{Bernevig}},\ and\ \bibinfo {author} {\bibfnamefont {A.}~\bibnamefont
			{Yazdani}},\ }\bibfield  {title} {\bibinfo {title} {Proposal for realizing
			{{Majorana}} fermions in chains of magnetic atoms on a superconductor},\
	}\href {https://doi.org/10.1103/PhysRevB.88.020407} {\bibfield  {journal}
		{\bibinfo  {journal} {Physical Review B}\ }\textbf {\bibinfo {volume} {88}},\
		\bibinfo {pages} {020407} (\bibinfo {year} {2013})}\BibitemShut {NoStop}%
	\bibitem [{\citenamefont {Pientka}\ \emph {et~al.}(2013)\citenamefont
		{Pientka}, \citenamefont {Glazman},\ and\ \citenamefont {{von
				Oppen}}}]{pientka_topological_2013}%
	\BibitemOpen
	\bibfield  {author} {\bibinfo {author} {\bibfnamefont {F.}~\bibnamefont
			{Pientka}}, \bibinfo {author} {\bibfnamefont {L.~I.}\ \bibnamefont
			{Glazman}},\ and\ \bibinfo {author} {\bibfnamefont {F.}~\bibnamefont {{von
					Oppen}}},\ }\bibfield  {title} {\bibinfo {title} {Topological superconducting
			phase in helical {{Shiba}} chains},\ }\href
	{https://doi.org/10.1103/PhysRevB.88.155420} {\bibfield  {journal} {\bibinfo
			{journal} {Physical Review B}\ }\textbf {\bibinfo {volume} {88}},\ \bibinfo
		{pages} {155420} (\bibinfo {year} {2013})}\BibitemShut {NoStop}%
	\bibitem [{\citenamefont {Tuegel}\ \emph {et~al.}(2019)\citenamefont {Tuegel},
		\citenamefont {Chua},\ and\ \citenamefont {Hughes}}]{tuegel_embedded_2019}%
	\BibitemOpen
	\bibfield  {author} {\bibinfo {author} {\bibfnamefont {T.~I.}\ \bibnamefont
			{Tuegel}}, \bibinfo {author} {\bibfnamefont {V.}~\bibnamefont {Chua}},\ and\
		\bibinfo {author} {\bibfnamefont {T.~L.}\ \bibnamefont {Hughes}},\ }\bibfield
	{title} {\bibinfo {title} {Embedded topological insulators},\ }\href
	{https://doi.org/10.1103/PhysRevB.100.115126} {\bibfield  {journal} {\bibinfo
			{journal} {Physical Review B}\ }\textbf {\bibinfo {volume} {100}},\ \bibinfo
		{pages} {115126} (\bibinfo {year} {2019})}\BibitemShut {NoStop}%
	\bibitem [{\citenamefont {Velury}\ and\ \citenamefont
		{Hughes}(2022)}]{velury_embedded_2022}%
	\BibitemOpen
	\bibfield  {author} {\bibinfo {author} {\bibfnamefont {S.}~\bibnamefont
			{Velury}}\ and\ \bibinfo {author} {\bibfnamefont {T.~L.}\ \bibnamefont
			{Hughes}},\ }\bibfield  {title} {\bibinfo {title} {Embedded topological
			semimetals},\ }\href {https://doi.org/10.1103/PhysRevB.105.184105} {\bibfield
		{journal} {\bibinfo  {journal} {Physical Review B}\ }\textbf {\bibinfo
			{volume} {105}},\ \bibinfo {pages} {184105} (\bibinfo {year}
		{2022})}\BibitemShut {NoStop}%
	\bibitem [{\citenamefont {Carroll}\ and\ \citenamefont
		{Braunecker}(2021{\natexlab{a}})}]{carroll_subgap_2021}%
	\BibitemOpen
	\bibfield  {author} {\bibinfo {author} {\bibfnamefont {C.~J.~F.}\
			\bibnamefont {Carroll}}\ and\ \bibinfo {author} {\bibfnamefont
			{B.}~\bibnamefont {Braunecker}},\ }\bibfield  {title} {\bibinfo {title}
		{Subgap states at ferromagnetic and spiral-ordered magnetic chains in
			two-dimensional superconductors. {{I}}. {{Continuum}} description},\ }\href
	{https://doi.org/10.1103/PhysRevB.104.245133} {\bibfield  {journal} {\bibinfo
			{journal} {Physical Review B}\ }\textbf {\bibinfo {volume} {104}},\ \bibinfo
		{pages} {245133} (\bibinfo {year} {2021}{\natexlab{a}})}\BibitemShut
	{NoStop}%
	\bibitem [{\citenamefont {Carroll}\ and\ \citenamefont
		{Braunecker}(2021{\natexlab{b}})}]{carroll_subgap_2021a}%
	\BibitemOpen
	\bibfield  {author} {\bibinfo {author} {\bibfnamefont {C.~J.~F.}\
			\bibnamefont {Carroll}}\ and\ \bibinfo {author} {\bibfnamefont
			{B.}~\bibnamefont {Braunecker}},\ }\bibfield  {title} {\bibinfo {title}
		{Subgap states at ferromagnetic and spiral-ordered magnetic chains in
			two-dimensional superconductors. {{II}}. {{Topological}} classification},\
	}\href {https://doi.org/10.1103/PhysRevB.104.245134} {\bibfield  {journal}
		{\bibinfo  {journal} {Physical Review B}\ }\textbf {\bibinfo {volume}
			{104}},\ \bibinfo {pages} {245134} (\bibinfo {year}
		{2021}{\natexlab{b}})}\BibitemShut {NoStop}%
	\bibitem [{\citenamefont {MullineauxSanders}\ and\ \citenamefont
		{Braunecker}(2024)}]{mullineauxsanders_topological_2024}%
	\BibitemOpen
	\bibfield  {author} {\bibinfo {author} {\bibfnamefont {H.}~\bibnamefont
			{MullineauxSanders}}\ and\ \bibinfo {author} {\bibfnamefont {B.}~\bibnamefont
			{Braunecker}},\ }\bibfield  {title} {\bibinfo {title} {Topological
			classification of one-dimensional chiral symmetric interfaces},\ }\href
	{https://doi.org/10.1103/PhysRevB.110.L241409} {\bibfield  {journal}
		{\bibinfo  {journal} {Physical Review B}\ }\textbf {\bibinfo {volume}
			{110}},\ \bibinfo {pages} {L241409} (\bibinfo {year} {2024})}\BibitemShut
	{NoStop}%
	\bibitem [{\citenamefont {Neupert}\ \emph {et~al.}(2016)\citenamefont
		{Neupert}, \citenamefont {Yazdani},\ and\ \citenamefont
		{Bernevig}}]{neupert_shiba_2016}%
	\BibitemOpen
	\bibfield  {author} {\bibinfo {author} {\bibfnamefont {T.}~\bibnamefont
			{Neupert}}, \bibinfo {author} {\bibfnamefont {A.}~\bibnamefont {Yazdani}},\
		and\ \bibinfo {author} {\bibfnamefont {B.~A.}\ \bibnamefont {Bernevig}},\
	}\bibfield  {title} {\bibinfo {title} {Shiba chains of scalar impurities on
			unconventional superconductors},\ }\href
	{https://doi.org/10.1103/PhysRevB.93.094508} {\bibfield  {journal} {\bibinfo
			{journal} {Physical Review B}\ }\textbf {\bibinfo {volume} {93}},\ \bibinfo
		{pages} {094508} (\bibinfo {year} {2016})}\BibitemShut {NoStop}%
	\bibitem [{\citenamefont {Wang}\ and\ \citenamefont
		{Wang}(2004)}]{wang_impurity_2004}%
	\BibitemOpen
	\bibfield  {author} {\bibinfo {author} {\bibfnamefont {Q.-H.}\ \bibnamefont
			{Wang}}\ and\ \bibinfo {author} {\bibfnamefont {Z.~D.}\ \bibnamefont
			{Wang}},\ }\bibfield  {title} {\bibinfo {title} {Impurity and interface bound
			states in $d_ {x^2 − y^2} + i d_{xy}$ and $p_x + i p_y$ superconductors},\
	}\href {https://doi.org/10.1103/PhysRevB.69.092502} {\bibfield  {journal}
		{\bibinfo  {journal} {Physical Review B}\ }\textbf {\bibinfo {volume} {69}},\
		\bibinfo {pages} {092502} (\bibinfo {year} {2004})}\BibitemShut {NoStop}%
	\bibitem [{\citenamefont {Shiba}(1968)}]{shiba_classical_1968}%
	\BibitemOpen
	\bibfield  {author} {\bibinfo {author} {\bibfnamefont {H.}~\bibnamefont
			{Shiba}},\ }\bibfield  {title} {\bibinfo {title} {Classical spins in
			superconductors},\ }\href {https://doi.org/10.1143/PTP.40.435} {\bibfield
		{journal} {\bibinfo  {journal} {Progress of Theoretical Physics}\ }\textbf
		{\bibinfo {volume} {40}},\ \bibinfo {pages} {435} (\bibinfo {year}
		{1968})}\BibitemShut {NoStop}%
	\bibitem [{\citenamefont {Choy}\ \emph {et~al.}(2011)\citenamefont {Choy},
		\citenamefont {Edge}, \citenamefont {Akhmerov},\ and\ \citenamefont
		{Beenakker}}]{choy_majorana_2011}%
	\BibitemOpen
	\bibfield  {author} {\bibinfo {author} {\bibfnamefont {T.-P.}\ \bibnamefont
			{Choy}}, \bibinfo {author} {\bibfnamefont {J.~M.}\ \bibnamefont {Edge}},
		\bibinfo {author} {\bibfnamefont {A.~R.}\ \bibnamefont {Akhmerov}},\ and\
		\bibinfo {author} {\bibfnamefont {C.~W.~J.}\ \bibnamefont {Beenakker}},\
	}\bibfield  {title} {\bibinfo {title} {Majorana fermions emerging from
			magnetic nanoparticles on a superconductor without spin-orbit coupling},\
	}\href {https://doi.org/10.1103/PhysRevB.84.195442} {\bibfield  {journal}
		{\bibinfo  {journal} {Physical Review B}\ }\textbf {\bibinfo {volume} {84}},\
		\bibinfo {pages} {195442} (\bibinfo {year} {2011})}\BibitemShut {NoStop}%
	\bibitem [{\citenamefont {Braunecker}\ and\ \citenamefont
		{Simon}(2013)}]{braunecker_interplay_2013}%
	\BibitemOpen
	\bibfield  {author} {\bibinfo {author} {\bibfnamefont {B.}~\bibnamefont
			{Braunecker}}\ and\ \bibinfo {author} {\bibfnamefont {P.}~\bibnamefont
			{Simon}},\ }\bibfield  {title} {\bibinfo {title} {Interplay between classical
			magnetic moments and superconductivity in quantum one-dimensional conductors:
			{{Toward}} a self-sustained topological {M}ajorana phase},\ }\href
	{https://doi.org/10.1103/PhysRevLett.111.147202} {\bibfield  {journal}
		{\bibinfo  {journal} {Physical Review Letters}\ }\textbf {\bibinfo {volume}
			{111}},\ \bibinfo {pages} {147202} (\bibinfo {year} {2013})}\BibitemShut
	{NoStop}%
	\bibitem [{\citenamefont {Reis}\ \emph {et~al.}(2014)\citenamefont {Reis},
		\citenamefont {Marchand},\ and\ \citenamefont
		{Franz}}]{reis_selforganized_2014}%
	\BibitemOpen
	\bibfield  {author} {\bibinfo {author} {\bibfnamefont {I.}~\bibnamefont
			{Reis}}, \bibinfo {author} {\bibfnamefont {D.~J.~J.}\ \bibnamefont
			{Marchand}},\ and\ \bibinfo {author} {\bibfnamefont {M.}~\bibnamefont
			{Franz}},\ }\bibfield  {title} {\bibinfo {title} {Self-organized topological
			state in a magnetic chain on the surface of a superconductor},\ }\href
	{https://doi.org/10.1103/PhysRevB.90.085124} {\bibfield  {journal} {\bibinfo
			{journal} {Physical Review B}\ }\textbf {\bibinfo {volume} {90}},\ \bibinfo
		{pages} {085124} (\bibinfo {year} {2014})}\BibitemShut {NoStop}%
	\bibitem [{\citenamefont {Weststr{\"o}m}\ \emph {et~al.}(2015)\citenamefont
		{Weststr{\"o}m}, \citenamefont {P{\"o}yh{\"o}nen},\ and\ \citenamefont
		{Ojanen}}]{weststrom_topological_2015}%
	\BibitemOpen
	\bibfield  {author} {\bibinfo {author} {\bibfnamefont {A.}~\bibnamefont
			{Weststr{\"o}m}}, \bibinfo {author} {\bibfnamefont {K.}~\bibnamefont
			{P{\"o}yh{\"o}nen}},\ and\ \bibinfo {author} {\bibfnamefont {T.}~\bibnamefont
			{Ojanen}},\ }\bibfield  {title} {\bibinfo {title} {Topological properties of
			helical {{Shiba}} chains with general impurity strength and hybridization},\
	}\href {https://doi.org/10.1103/PhysRevB.91.064502} {\bibfield  {journal}
		{\bibinfo  {journal} {Physical Review B}\ }\textbf {\bibinfo {volume} {91}},\
		\bibinfo {pages} {064502} (\bibinfo {year} {2015})}\BibitemShut {NoStop}%
	\bibitem [{\citenamefont {Christensen}\ \emph {et~al.}(2016)\citenamefont
		{Christensen}, \citenamefont {Schecter}, \citenamefont {Flensberg},
		\citenamefont {Andersen},\ and\ \citenamefont
		{Paaske}}]{christensen_spiral_2016}%
	\BibitemOpen
	\bibfield  {author} {\bibinfo {author} {\bibfnamefont {M.~H.}\ \bibnamefont
			{Christensen}}, \bibinfo {author} {\bibfnamefont {M.}~\bibnamefont
			{Schecter}}, \bibinfo {author} {\bibfnamefont {K.}~\bibnamefont {Flensberg}},
		\bibinfo {author} {\bibfnamefont {B.~M.}\ \bibnamefont {Andersen}},\ and\
		\bibinfo {author} {\bibfnamefont {J.}~\bibnamefont {Paaske}},\ }\bibfield
	{title} {\bibinfo {title} {Spiral magnetic order and topological
			superconductivity in a chain of magnetic adatoms on a two-dimensional
			superconductor},\ }\href {https://doi.org/10.1103/PhysRevB.94.144509}
	{\bibfield  {journal} {\bibinfo  {journal} {Physical Review B}\ }\textbf
		{\bibinfo {volume} {94}},\ \bibinfo {pages} {144509} (\bibinfo {year}
		{2016})}\BibitemShut {NoStop}%
	\bibitem [{\citenamefont {Pawlak}\ \emph {et~al.}(2019)\citenamefont {Pawlak},
		\citenamefont {Hoffman}, \citenamefont {Klinovaja}, \citenamefont {Loss},\
		and\ \citenamefont {Meyer}}]{pawlak_majorana_2019}%
	\BibitemOpen
	\bibfield  {author} {\bibinfo {author} {\bibfnamefont {R.}~\bibnamefont
			{Pawlak}}, \bibinfo {author} {\bibfnamefont {S.}~\bibnamefont {Hoffman}},
		\bibinfo {author} {\bibfnamefont {J.}~\bibnamefont {Klinovaja}}, \bibinfo
		{author} {\bibfnamefont {D.}~\bibnamefont {Loss}},\ and\ \bibinfo {author}
		{\bibfnamefont {E.}~\bibnamefont {Meyer}},\ }\bibfield  {title} {\bibinfo
		{title} {Majorana fermions in magnetic chains},\ }\href
	{https://doi.org/10.1016/j.ppnp.2019.04.004} {\bibfield  {journal} {\bibinfo
			{journal} {Progress in Particle and Nuclear Physics}\ }\textbf {\bibinfo
			{volume} {107}},\ \bibinfo {pages} {1} (\bibinfo {year} {2019})}\BibitemShut
	{NoStop}%
	\bibitem [{\citenamefont {Klinovaja}\ \emph {et~al.}(2013)\citenamefont
		{Klinovaja}, \citenamefont {Stano}, \citenamefont {Yazdani},\ and\
		\citenamefont {Loss}}]{klinovaja_topological_2013}%
	\BibitemOpen
	\bibfield  {author} {\bibinfo {author} {\bibfnamefont {J.}~\bibnamefont
			{Klinovaja}}, \bibinfo {author} {\bibfnamefont {P.}~\bibnamefont {Stano}},
		\bibinfo {author} {\bibfnamefont {A.}~\bibnamefont {Yazdani}},\ and\ \bibinfo
		{author} {\bibfnamefont {D.}~\bibnamefont {Loss}},\ }\bibfield  {title}
	{\bibinfo {title} {Topological superconductivity and {M}ajorana fermions in
			{RKKY} systems},\ }\href {https://doi.org/10.1103/PhysRevLett.111.186805}
	{\bibfield  {journal} {\bibinfo  {journal} {Physical Review Letters}\
		}\textbf {\bibinfo {volume} {111}},\ \bibinfo {pages} {186805} (\bibinfo
		{year} {2013})}\BibitemShut {NoStop}%
	\bibitem [{\citenamefont {Vazifeh}\ and\ \citenamefont
		{Franz}(2013)}]{vazifeh_selforganized_2013}%
	\BibitemOpen
	\bibfield  {author} {\bibinfo {author} {\bibfnamefont {M.~M.}\ \bibnamefont
			{Vazifeh}}\ and\ \bibinfo {author} {\bibfnamefont {M.}~\bibnamefont
			{Franz}},\ }\bibfield  {title} {\bibinfo {title} {Self-organized topological
			state with {M}ajorana fermions},\ }\href
	{https://doi.org/10.1103/PhysRevLett.111.206802} {\bibfield  {journal}
		{\bibinfo  {journal} {Physical Review Letters}\ }\textbf {\bibinfo {volume}
			{111}},\ \bibinfo {pages} {206802} (\bibinfo {year} {2013})}\BibitemShut
	{NoStop}%
	\bibitem [{\citenamefont {Schecter}\ \emph {et~al.}(2015)\citenamefont
		{Schecter}, \citenamefont {Rudner},\ and\ \citenamefont
		{Flensberg}}]{schecter_spinlattice_2015}%
	\BibitemOpen
	\bibfield  {author} {\bibinfo {author} {\bibfnamefont {M.}~\bibnamefont
			{Schecter}}, \bibinfo {author} {\bibfnamefont {M.~S.}\ \bibnamefont
			{Rudner}},\ and\ \bibinfo {author} {\bibfnamefont {K.}~\bibnamefont
			{Flensberg}},\ }\bibfield  {title} {\bibinfo {title} {Spin-lattice order in
			one-dimensional conductors: {B}eyond the {RKKY} effect},\ }\href
	{https://doi.org/10.1103/PhysRevLett.114.247205} {\bibfield  {journal}
		{\bibinfo  {journal} {Physical Review Letters}\ }\textbf {\bibinfo {volume}
			{114}},\ \bibinfo {pages} {247205} (\bibinfo {year} {2015})}\BibitemShut
	{NoStop}%
	\bibitem [{\citenamefont {P{\"o}yh{\"o}nen}\ \emph {et~al.}(2016)\citenamefont
		{P{\"o}yh{\"o}nen}, \citenamefont {Weststr{\"o}m},\ and\ \citenamefont
		{Ojanen}}]{poyhonen_topological_2016}%
	\BibitemOpen
	\bibfield  {author} {\bibinfo {author} {\bibfnamefont {K.}~\bibnamefont
			{P{\"o}yh{\"o}nen}}, \bibinfo {author} {\bibfnamefont {A.}~\bibnamefont
			{Weststr{\"o}m}},\ and\ \bibinfo {author} {\bibfnamefont {T.}~\bibnamefont
			{Ojanen}},\ }\bibfield  {title} {\bibinfo {title} {Topological
			superconductivity in ferromagnetic atom chains beyond the deep-impurity
			regime},\ }\href {https://doi.org/10.1103/PhysRevB.93.014517} {\bibfield
		{journal} {\bibinfo  {journal} {Physical Review B}\ }\textbf {\bibinfo
			{volume} {93}},\ \bibinfo {pages} {014517} (\bibinfo {year}
		{2016})}\BibitemShut {NoStop}%
	\bibitem [{\citenamefont {Li}\ \emph {et~al.}(2014)\citenamefont {Li},
		\citenamefont {Chen}, \citenamefont {Drozdov}, \citenamefont {Yazdani},
		\citenamefont {Bernevig},\ and\ \citenamefont
		{MacDonald}}]{li_topological_2014}%
	\BibitemOpen
	\bibfield  {author} {\bibinfo {author} {\bibfnamefont {J.}~\bibnamefont
			{Li}}, \bibinfo {author} {\bibfnamefont {H.}~\bibnamefont {Chen}}, \bibinfo
		{author} {\bibfnamefont {I.~K.}\ \bibnamefont {Drozdov}}, \bibinfo {author}
		{\bibfnamefont {A.}~\bibnamefont {Yazdani}}, \bibinfo {author} {\bibfnamefont
			{B.~A.}\ \bibnamefont {Bernevig}},\ and\ \bibinfo {author} {\bibfnamefont
			{A.~H.}\ \bibnamefont {MacDonald}},\ }\bibfield  {title} {\bibinfo {title}
		{Topological superconductivity induced by ferromagnetic metal chains},\
	}\href {https://doi.org/10.1103/PhysRevB.90.235433} {\bibfield  {journal}
		{\bibinfo  {journal} {Physical Review B}\ }\textbf {\bibinfo {volume} {90}},\
		\bibinfo {pages} {235433} (\bibinfo {year} {2014})}\BibitemShut {NoStop}%
	\bibitem [{\citenamefont {Brydon}\ \emph {et~al.}(2015)\citenamefont {Brydon},
		\citenamefont {Das~Sarma}, \citenamefont {Hui},\ and\ \citenamefont
		{Sau}}]{brydon_topological_2015}%
	\BibitemOpen
	\bibfield  {author} {\bibinfo {author} {\bibfnamefont {P.~M.~R.}\
			\bibnamefont {Brydon}}, \bibinfo {author} {\bibfnamefont {S.}~\bibnamefont
			{Das~Sarma}}, \bibinfo {author} {\bibfnamefont {H.-Y.}\ \bibnamefont {Hui}},\
		and\ \bibinfo {author} {\bibfnamefont {J.~D.}\ \bibnamefont {Sau}},\
	}\bibfield  {title} {\bibinfo {title} {Topological {{Yu-Shiba-Rusinov}} chain
			from spin-orbit coupling},\ }\href
	{https://doi.org/10.1103/PhysRevB.91.064505} {\bibfield  {journal} {\bibinfo
			{journal} {Physical Review B}\ }\textbf {\bibinfo {volume} {91}},\ \bibinfo
		{pages} {064505} (\bibinfo {year} {2015})}\BibitemShut {NoStop}%
	\bibitem [{\citenamefont {Sedlmayr}\ \emph {et~al.}(2021)\citenamefont
		{Sedlmayr}, \citenamefont {Kaladzhyan},\ and\ \citenamefont
		{Bena}}]{sedlmayr_analytical_2021}%
	\BibitemOpen
	\bibfield  {author} {\bibinfo {author} {\bibfnamefont {N.}~\bibnamefont
			{Sedlmayr}}, \bibinfo {author} {\bibfnamefont {V.}~\bibnamefont
			{Kaladzhyan}},\ and\ \bibinfo {author} {\bibfnamefont {C.}~\bibnamefont
			{Bena}},\ }\bibfield  {title} {\bibinfo {title} {Analytical and
			semianalytical tools to determine the topological character of {{Shiba}}
			chains},\ }\href {https://doi.org/10.1103/PhysRevB.104.024508} {\bibfield
		{journal} {\bibinfo  {journal} {Physical Review B}\ }\textbf {\bibinfo
			{volume} {104}},\ \bibinfo {pages} {024508} (\bibinfo {year}
		{2021})}\BibitemShut {NoStop}%
	\bibitem [{\citenamefont {Ny{\'a}ri}\ \emph {et~al.}(2023)\citenamefont
		{Ny{\'a}ri}, \citenamefont {L{\'a}szl{\'o}ffy}, \citenamefont {Csire},
		\citenamefont {Szunyogh},\ and\ \citenamefont
		{{\'U}jfalussy}}]{nyari_topological_2023}%
	\BibitemOpen
	\bibfield  {author} {\bibinfo {author} {\bibfnamefont {B.}~\bibnamefont
			{Ny{\'a}ri}}, \bibinfo {author} {\bibfnamefont {A.}~\bibnamefont
			{L{\'a}szl{\'o}ffy}}, \bibinfo {author} {\bibfnamefont {G.}~\bibnamefont
			{Csire}}, \bibinfo {author} {\bibfnamefont {L.}~\bibnamefont {Szunyogh}},\
		and\ \bibinfo {author} {\bibfnamefont {B.}~\bibnamefont {{\'U}jfalussy}},\
	}\bibfield  {title} {\bibinfo {title} {Topological superconductivity from
			first principles. {{I}}. {{Shiba}} band structure and topological edge states
			of artificial spin chains},\ }\href
	{https://doi.org/10.1103/PhysRevB.108.134512} {\bibfield  {journal} {\bibinfo
			{journal} {Physical Review B}\ }\textbf {\bibinfo {volume} {108}},\ \bibinfo
		{pages} {134512} (\bibinfo {year} {2023})}\BibitemShut {NoStop}%
	\bibitem [{\citenamefont {L{\'a}szl{\'o}ffy}\ \emph {et~al.}(2023)\citenamefont
		{L{\'a}szl{\'o}ffy}, \citenamefont {Ny{\'a}ri}, \citenamefont {Csire},
		\citenamefont {Szunyogh},\ and\ \citenamefont
		{{\'U}jfalussy}}]{laszloffy_topological_2023}%
	\BibitemOpen
	\bibfield  {author} {\bibinfo {author} {\bibfnamefont {A.}~\bibnamefont
			{L{\'a}szl{\'o}ffy}}, \bibinfo {author} {\bibfnamefont {B.}~\bibnamefont
			{Ny{\'a}ri}}, \bibinfo {author} {\bibfnamefont {G.}~\bibnamefont {Csire}},
		\bibinfo {author} {\bibfnamefont {L.}~\bibnamefont {Szunyogh}},\ and\
		\bibinfo {author} {\bibfnamefont {B.}~\bibnamefont {{\'U}jfalussy}},\
	}\bibfield  {title} {\bibinfo {title} {Topological superconductivity from
			first principles. {{II}}. {{Effects}} from manipulation of spin spirals:
			{{Topological}} fragmentation, braiding, and quasi-{{Majorana}} bound
			states},\ }\href {https://doi.org/10.1103/PhysRevB.108.134513} {\bibfield
		{journal} {\bibinfo  {journal} {Physical Review B}\ }\textbf {\bibinfo
			{volume} {108}},\ \bibinfo {pages} {134513} (\bibinfo {year}
		{2023})}\BibitemShut {NoStop}%
	\bibitem [{\citenamefont {{Nadj-Perge}}\ \emph {et~al.}(2014)\citenamefont
		{{Nadj-Perge}}, \citenamefont {Drozdov}, \citenamefont {Li}, \citenamefont
		{Chen}, \citenamefont {Jeon}, \citenamefont {Seo}, \citenamefont {MacDonald},
		\citenamefont {Bernevig},\ and\ \citenamefont
		{Yazdani}}]{nadj-perge_observation_2014}%
	\BibitemOpen
	\bibfield  {author} {\bibinfo {author} {\bibfnamefont {S.}~\bibnamefont
			{{Nadj-Perge}}}, \bibinfo {author} {\bibfnamefont {I.~K.}\ \bibnamefont
			{Drozdov}}, \bibinfo {author} {\bibfnamefont {J.}~\bibnamefont {Li}},
		\bibinfo {author} {\bibfnamefont {H.}~\bibnamefont {Chen}}, \bibinfo {author}
		{\bibfnamefont {S.}~\bibnamefont {Jeon}}, \bibinfo {author} {\bibfnamefont
			{J.}~\bibnamefont {Seo}}, \bibinfo {author} {\bibfnamefont {A.~H.}\
			\bibnamefont {MacDonald}}, \bibinfo {author} {\bibfnamefont {B.~A.}\
			\bibnamefont {Bernevig}},\ and\ \bibinfo {author} {\bibfnamefont
			{A.}~\bibnamefont {Yazdani}},\ }\bibfield  {title} {\bibinfo {title}
		{Observation of {{Majorana}} fermions in ferromagnetic atomic chains on a
			superconductor},\ }\href {https://doi.org/10.1126/science.1259327} {\bibfield
		{journal} {\bibinfo  {journal} {Science}\ }\textbf {\bibinfo {volume}
			{346}},\ \bibinfo {pages} {602} (\bibinfo {year} {2014})}\BibitemShut
	{NoStop}%
	\bibitem [{\citenamefont {Ruby}\ \emph {et~al.}(2015)\citenamefont {Ruby},
		\citenamefont {Pientka}, \citenamefont {Peng}, \citenamefont {Von~Oppen},
		\citenamefont {Heinrich},\ and\ \citenamefont {Franke}}]{ruby_end_2015}%
	\BibitemOpen
	\bibfield  {author} {\bibinfo {author} {\bibfnamefont {M.}~\bibnamefont
			{Ruby}}, \bibinfo {author} {\bibfnamefont {F.}~\bibnamefont {Pientka}},
		\bibinfo {author} {\bibfnamefont {Y.}~\bibnamefont {Peng}}, \bibinfo {author}
		{\bibfnamefont {F.}~\bibnamefont {Von~Oppen}}, \bibinfo {author}
		{\bibfnamefont {B.~W.}\ \bibnamefont {Heinrich}},\ and\ \bibinfo {author}
		{\bibfnamefont {K.~J.}\ \bibnamefont {Franke}},\ }\bibfield  {title}
	{\bibinfo {title} {End states and subgap structure in proximity-coupled
			chains of magnetic adatoms},\ }\href
	{https://doi.org/10.1103/PhysRevLett.115.197204} {\bibfield  {journal}
		{\bibinfo  {journal} {Physical Review Letters}\ }\textbf {\bibinfo {volume}
			{115}},\ \bibinfo {pages} {197204} (\bibinfo {year} {2015})}\BibitemShut
	{NoStop}%
	\bibitem [{\citenamefont {Ruby}\ \emph {et~al.}(2017)\citenamefont {Ruby},
		\citenamefont {Heinrich}, \citenamefont {Peng}, \citenamefont {{von Oppen}},\
		and\ \citenamefont {Franke}}]{ruby_exploring_2017}%
	\BibitemOpen
	\bibfield  {author} {\bibinfo {author} {\bibfnamefont {M.}~\bibnamefont
			{Ruby}}, \bibinfo {author} {\bibfnamefont {B.~W.}\ \bibnamefont {Heinrich}},
		\bibinfo {author} {\bibfnamefont {Y.}~\bibnamefont {Peng}}, \bibinfo {author}
		{\bibfnamefont {F.}~\bibnamefont {{von Oppen}}},\ and\ \bibinfo {author}
		{\bibfnamefont {K.~J.}\ \bibnamefont {Franke}},\ }\bibfield  {title}
	{\bibinfo {title} {Exploring a proximity-coupled {Co} chain on {{Pb}}(110) as
			a possible {M}ajorana platform},\ }\href
	{https://doi.org/10.1021/acs.nanolett.7b01728} {\bibfield  {journal}
		{\bibinfo  {journal} {Nano Letters}\ }\textbf {\bibinfo {volume} {17}},\
		\bibinfo {pages} {4473} (\bibinfo {year} {2017})}\BibitemShut {NoStop}%
	\bibitem [{\citenamefont {Feldman}\ \emph {et~al.}(2017)\citenamefont
		{Feldman}, \citenamefont {Randeria}, \citenamefont {Li}, \citenamefont
		{Jeon}, \citenamefont {Xie}, \citenamefont {Wang}, \citenamefont {Drozdov},
		\citenamefont {Andrei~Bernevig},\ and\ \citenamefont
		{Yazdani}}]{feldman_highresolution_2017}%
	\BibitemOpen
	\bibfield  {author} {\bibinfo {author} {\bibfnamefont {B.~E.}\ \bibnamefont
			{Feldman}}, \bibinfo {author} {\bibfnamefont {M.~T.}\ \bibnamefont
			{Randeria}}, \bibinfo {author} {\bibfnamefont {J.}~\bibnamefont {Li}},
		\bibinfo {author} {\bibfnamefont {S.}~\bibnamefont {Jeon}}, \bibinfo {author}
		{\bibfnamefont {Y.}~\bibnamefont {Xie}}, \bibinfo {author} {\bibfnamefont
			{Z.}~\bibnamefont {Wang}}, \bibinfo {author} {\bibfnamefont {I.~K.}\
			\bibnamefont {Drozdov}}, \bibinfo {author} {\bibfnamefont {B.}~\bibnamefont
			{Andrei~Bernevig}},\ and\ \bibinfo {author} {\bibfnamefont {A.}~\bibnamefont
			{Yazdani}},\ }\bibfield  {title} {\bibinfo {title} {High-resolution studies
			of the {{Majorana}} atomic chain platform},\ }\href
	{https://doi.org/10.1038/nphys3947} {\bibfield  {journal} {\bibinfo
			{journal} {Nature Physics}\ }\textbf {\bibinfo {volume} {13}},\ \bibinfo
		{pages} {286} (\bibinfo {year} {2017})}\BibitemShut {NoStop}%
	\bibitem [{\citenamefont {Schneider}\ \emph {et~al.}(2020)\citenamefont
		{Schneider}, \citenamefont {Brinker}, \citenamefont {Steinbrecher},
		\citenamefont {Hermenau}, \citenamefont {Posske}, \citenamefont {{dos Santos
				Dias}}, \citenamefont {Lounis}, \citenamefont {Wiesendanger},\ and\
		\citenamefont {Wiebe}}]{schneider_controlling_2020}%
	\BibitemOpen
	\bibfield  {author} {\bibinfo {author} {\bibfnamefont {L.}~\bibnamefont
			{Schneider}}, \bibinfo {author} {\bibfnamefont {S.}~\bibnamefont {Brinker}},
		\bibinfo {author} {\bibfnamefont {M.}~\bibnamefont {Steinbrecher}}, \bibinfo
		{author} {\bibfnamefont {J.}~\bibnamefont {Hermenau}}, \bibinfo {author}
		{\bibfnamefont {T.}~\bibnamefont {Posske}}, \bibinfo {author} {\bibfnamefont
			{M.}~\bibnamefont {{dos Santos Dias}}}, \bibinfo {author} {\bibfnamefont
			{S.}~\bibnamefont {Lounis}}, \bibinfo {author} {\bibfnamefont
			{R.}~\bibnamefont {Wiesendanger}},\ and\ \bibinfo {author} {\bibfnamefont
			{J.}~\bibnamefont {Wiebe}},\ }\bibfield  {title} {\bibinfo {title}
		{Controlling in-gap end states by linking nonmagnetic atoms and
			artificially-constructed spin chains on superconductors},\ }\href
	{https://doi.org/10.1038/s41467-020-18540-3} {\bibfield  {journal} {\bibinfo
			{journal} {Nature Communications}\ }\textbf {\bibinfo {volume} {11}},\
		\bibinfo {pages} {4707} (\bibinfo {year} {2020})}\BibitemShut {NoStop}%
	\bibitem [{\citenamefont {Kim}\ \emph {et~al.}(2018)\citenamefont {Kim},
		\citenamefont {{Palacio-Morales}}, \citenamefont {Posske}, \citenamefont
		{R{\'o}zsa}, \citenamefont {Palot{\'a}s}, \citenamefont {Szunyogh},
		\citenamefont {Thorwart},\ and\ \citenamefont
		{Wiesendanger}}]{kim_tailoring_2018}%
	\BibitemOpen
	\bibfield  {author} {\bibinfo {author} {\bibfnamefont {H.}~\bibnamefont
			{Kim}}, \bibinfo {author} {\bibfnamefont {A.}~\bibnamefont
			{{Palacio-Morales}}}, \bibinfo {author} {\bibfnamefont {T.}~\bibnamefont
			{Posske}}, \bibinfo {author} {\bibfnamefont {L.}~\bibnamefont {R{\'o}zsa}},
		\bibinfo {author} {\bibfnamefont {K.}~\bibnamefont {Palot{\'a}s}}, \bibinfo
		{author} {\bibfnamefont {L.}~\bibnamefont {Szunyogh}}, \bibinfo {author}
		{\bibfnamefont {M.}~\bibnamefont {Thorwart}},\ and\ \bibinfo {author}
		{\bibfnamefont {R.}~\bibnamefont {Wiesendanger}},\ }\bibfield  {title}
	{\bibinfo {title} {Toward tailoring {{Majorana}} bound states in artificially
			constructed magnetic atom chains on elemental superconductors},\ }\href
	{https://doi.org/10.1126/sciadv.aar5251} {\bibfield  {journal} {\bibinfo
			{journal} {Science Advances}\ }\textbf {\bibinfo {volume} {4}},\ \bibinfo
		{pages} {eaar5251} (\bibinfo {year} {2018})}\BibitemShut {NoStop}%
	\bibitem [{\citenamefont {Pawlak}\ \emph {et~al.}(2016)\citenamefont {Pawlak},
		\citenamefont {Kisiel}, \citenamefont {Klinovaja}, \citenamefont {Meier},
		\citenamefont {Kawai}, \citenamefont {Glatzel}, \citenamefont {Loss},\ and\
		\citenamefont {Meyer}}]{pawlak_probing_2016}%
	\BibitemOpen
	\bibfield  {author} {\bibinfo {author} {\bibfnamefont {R.}~\bibnamefont
			{Pawlak}}, \bibinfo {author} {\bibfnamefont {M.}~\bibnamefont {Kisiel}},
		\bibinfo {author} {\bibfnamefont {J.}~\bibnamefont {Klinovaja}}, \bibinfo
		{author} {\bibfnamefont {T.}~\bibnamefont {Meier}}, \bibinfo {author}
		{\bibfnamefont {S.}~\bibnamefont {Kawai}}, \bibinfo {author} {\bibfnamefont
			{T.}~\bibnamefont {Glatzel}}, \bibinfo {author} {\bibfnamefont
			{D.}~\bibnamefont {Loss}},\ and\ \bibinfo {author} {\bibfnamefont
			{E.}~\bibnamefont {Meyer}},\ }\bibfield  {title} {\bibinfo {title} {Probing
			atomic structure and {{Majorana}} wavefunctions in mono-atomic {{Fe}} chains
			on superconducting {{Pb}} surface},\ }\href
	{https://doi.org/10.1038/npjqi.2016.35} {\bibfield  {journal} {\bibinfo
			{journal} {npj Quantum Information}\ }\textbf {\bibinfo {volume} {2}},\
		\bibinfo {pages} {1} (\bibinfo {year} {2016})}\BibitemShut {NoStop}%
	\bibitem [{\citenamefont {Kitaev}(2001)}]{kitaev_unpaired_2001}%
	\BibitemOpen
	\bibfield  {author} {\bibinfo {author} {\bibfnamefont {A.~Y.}\ \bibnamefont
			{Kitaev}},\ }\bibfield  {title} {\bibinfo {title} {Unpaired {{Majorana}}
			fermions in quantum wires},\ }\href
	{https://doi.org/10.1070/1063-7869/44/10S/S29} {\bibfield  {journal}
		{\bibinfo  {journal} {Physics Uspekhi}\ }\textbf {\bibinfo {volume} {44}},\
		\bibinfo {pages} {131} (\bibinfo {year} {2001})}\BibitemShut {NoStop}%
	\bibitem [{\citenamefont {Yu}(1965)}]{yuluh_bound_1965}%
	\BibitemOpen
	\bibfield  {author} {\bibinfo {author} {\bibfnamefont {L.}~\bibnamefont
			{Yu}},\ }\bibfield  {title} {\bibinfo {title} {Bound state in superconductors
			with paramagnetic impurities},\ }\href {https://doi.org/10.7498/aps.21.75}
	{\bibfield  {journal} {\bibinfo  {journal} {Acta Physica Sinica}\ }\textbf
		{\bibinfo {volume} {21}},\ \bibinfo {pages} {75} (\bibinfo {year}
		{1965})}\BibitemShut {NoStop}%
	\bibitem [{\citenamefont {Rusinov}(1969)}]{rusinov_superconductivity_1969}%
	\BibitemOpen
	\bibfield  {author} {\bibinfo {author} {\bibfnamefont {{\relax A.
					I.}.}~\bibnamefont {Rusinov}},\ }\bibfield  {title} {\bibinfo {title}
		{Superconductivity near a paramagnetic impurity},\ }\href@noop {} {\bibfield
		{journal} {\bibinfo  {journal} {JETP Letters}\ }\textbf {\bibinfo {volume}
			{9}},\ \bibinfo {pages} {85} (\bibinfo {year} {1969})}\BibitemShut {NoStop}%
	\bibitem [{\citenamefont {Balatsky}\ \emph {et~al.}(2006)\citenamefont
		{Balatsky}, \citenamefont {Vekhter},\ and\ \citenamefont
		{Zhu}}]{balatsky_impurityinduced_2006}%
	\BibitemOpen
	\bibfield  {author} {\bibinfo {author} {\bibfnamefont {A.~V.}\ \bibnamefont
			{Balatsky}}, \bibinfo {author} {\bibfnamefont {I.}~\bibnamefont {Vekhter}},\
		and\ \bibinfo {author} {\bibfnamefont {J.-X.}\ \bibnamefont {Zhu}},\
	}\bibfield  {title} {\bibinfo {title} {Impurity-induced states in
			conventional and unconventional superconductors},\ }\href
	{https://doi.org/10.1103/RevModPhys.78.373} {\bibfield  {journal} {\bibinfo
			{journal} {Reviews of Modern Physics}\ }\textbf {\bibinfo {volume} {78}},\
		\bibinfo {pages} {373} (\bibinfo {year} {2006})}\BibitemShut {NoStop}%
	\bibitem [{\citenamefont {M{\'e}nard}\ \emph {et~al.}(2015)\citenamefont
		{M{\'e}nard}, \citenamefont {Guissart}, \citenamefont {Brun}, \citenamefont
		{Pons}, \citenamefont {Stolyarov}, \citenamefont {Debontridder},
		\citenamefont {Leclerc}, \citenamefont {Janod}, \citenamefont {Cario},
		\citenamefont {Roditchev}, \citenamefont {Simon},\ and\ \citenamefont
		{Cren}}]{menard_coherent_2015}%
	\BibitemOpen
	\bibfield  {author} {\bibinfo {author} {\bibfnamefont {G.~C.}\ \bibnamefont
			{M{\'e}nard}}, \bibinfo {author} {\bibfnamefont {S.}~\bibnamefont
			{Guissart}}, \bibinfo {author} {\bibfnamefont {C.}~\bibnamefont {Brun}},
		\bibinfo {author} {\bibfnamefont {S.}~\bibnamefont {Pons}}, \bibinfo {author}
		{\bibfnamefont {V.~S.}\ \bibnamefont {Stolyarov}}, \bibinfo {author}
		{\bibfnamefont {F.}~\bibnamefont {Debontridder}}, \bibinfo {author}
		{\bibfnamefont {M.~V.}\ \bibnamefont {Leclerc}}, \bibinfo {author}
		{\bibfnamefont {E.}~\bibnamefont {Janod}}, \bibinfo {author} {\bibfnamefont
			{L.}~\bibnamefont {Cario}}, \bibinfo {author} {\bibfnamefont
			{D.}~\bibnamefont {Roditchev}}, \bibinfo {author} {\bibfnamefont
			{P.}~\bibnamefont {Simon}},\ and\ \bibinfo {author} {\bibfnamefont
			{T.}~\bibnamefont {Cren}},\ }\bibfield  {title} {\bibinfo {title} {Coherent
			long-range magnetic bound states in a superconductor},\ }\href
	{https://doi.org/10.1038/nphys3508} {\bibfield  {journal} {\bibinfo
			{journal} {Nature Physics}\ }\textbf {\bibinfo {volume} {11}},\ \bibinfo
		{pages} {1013} (\bibinfo {year} {2015})}\BibitemShut {NoStop}%
	\bibitem [{\citenamefont {Volovik}(2009)}]{volovik_universe_2009}%
	\BibitemOpen
	\bibfield  {author} {\bibinfo {author} {\bibfnamefont {G.~E.}\ \bibnamefont
			{Volovik}},\ }\href
	{https://doi.org/10.1093/acprof:oso/9780199564842.001.0001} {\emph {\bibinfo
			{title} {The {{Universe}} in a {{Helium Droplet}}}}},\ \bibinfo {edition}
	{1st}\ ed.\ (\bibinfo  {publisher} {Oxford University Press, Oxford},\
	\bibinfo {year} {2009})\BibitemShut {NoStop}%
	\bibitem [{\citenamefont {Wang}\ and\ \citenamefont
		{Zhang}(2012)}]{wang_simplified_2012}%
	\BibitemOpen
	\bibfield  {author} {\bibinfo {author} {\bibfnamefont {Z.}~\bibnamefont
			{Wang}}\ and\ \bibinfo {author} {\bibfnamefont {S.-C.}\ \bibnamefont
			{Zhang}},\ }\bibfield  {title} {\bibinfo {title} {Simplified topological
			invariants for interacting insulators},\ }\href
	{https://doi.org/10.1103/PhysRevX.2.031008} {\bibfield  {journal} {\bibinfo
			{journal} {Physical Review X}\ }\textbf {\bibinfo {volume} {2}},\ \bibinfo
		{pages} {031008} (\bibinfo {year} {2012})}\BibitemShut {NoStop}%
	\bibitem [{\citenamefont {Wang}\ and\ \citenamefont
		{Yan}(2013)}]{wang_topological_2013}%
	\BibitemOpen
	\bibfield  {author} {\bibinfo {author} {\bibfnamefont {Z.}~\bibnamefont
			{Wang}}\ and\ \bibinfo {author} {\bibfnamefont {B.}~\bibnamefont {Yan}},\
	}\bibfield  {title} {\bibinfo {title} {Topological {{Hamiltonian}} as an
			exact tool for topological invariants},\ }\href
	{https://doi.org/10.1088/0953-8984/25/15/155601} {\bibfield  {journal}
		{\bibinfo  {journal} {Journal of Physics: Condensed Matter}\ }\textbf
		{\bibinfo {volume} {25}},\ \bibinfo {pages} {155601} (\bibinfo {year}
		{2013})}\BibitemShut {NoStop}%
	\bibitem [{\citenamefont {Bianco}\ and\ \citenamefont
		{Resta}(2011)}]{bianco_mapping_2011}%
	\BibitemOpen
	\bibfield  {author} {\bibinfo {author} {\bibfnamefont {R.}~\bibnamefont
			{Bianco}}\ and\ \bibinfo {author} {\bibfnamefont {R.}~\bibnamefont {Resta}},\
	}\bibfield  {title} {\bibinfo {title} {Mapping topological order in
			coordinate space},\ }\href {https://doi.org/10.1103/PhysRevB.84.241106}
	{\bibfield  {journal} {\bibinfo  {journal} {Physical Review B}\ }\textbf
		{\bibinfo {volume} {84}},\ \bibinfo {pages} {241106} (\bibinfo {year}
		{2011})}\BibitemShut {NoStop}%
	\bibitem [{\citenamefont {Caio}\ \emph {et~al.}(2019)\citenamefont {Caio},
		\citenamefont {M{\"o}ller}, \citenamefont {Cooper},\ and\ \citenamefont
		{Bhaseen}}]{caio_topological_2019}%
	\BibitemOpen
	\bibfield  {author} {\bibinfo {author} {\bibfnamefont {M.~D.}\ \bibnamefont
			{Caio}}, \bibinfo {author} {\bibfnamefont {G.}~\bibnamefont {M{\"o}ller}},
		\bibinfo {author} {\bibfnamefont {N.~R.}\ \bibnamefont {Cooper}},\ and\
		\bibinfo {author} {\bibfnamefont {M.~J.}\ \bibnamefont {Bhaseen}},\
	}\bibfield  {title} {\bibinfo {title} {Topological marker currents in
			{{Chern}} insulators},\ }\href {https://doi.org/10.1038/s41567-018-0390-7}
	{\bibfield  {journal} {\bibinfo  {journal} {Nature Physics}\ }\textbf
		{\bibinfo {volume} {15}},\ \bibinfo {pages} {257} (\bibinfo {year}
		{2019})}\BibitemShut {NoStop}%
	\bibitem [{\citenamefont {{Mondragon-Shem}}\ \emph {et~al.}(2014)\citenamefont
		{{Mondragon-Shem}}, \citenamefont {Hughes}, \citenamefont {Song},\ and\
		\citenamefont {Prodan}}]{mondragon-shem_topological_2014}%
	\BibitemOpen
	\bibfield  {author} {\bibinfo {author} {\bibfnamefont {I.}~\bibnamefont
			{{Mondragon-Shem}}}, \bibinfo {author} {\bibfnamefont {T.~L.}\ \bibnamefont
			{Hughes}}, \bibinfo {author} {\bibfnamefont {J.}~\bibnamefont {Song}},\ and\
		\bibinfo {author} {\bibfnamefont {E.}~\bibnamefont {Prodan}},\ }\bibfield
	{title} {\bibinfo {title} {Topological criticality in the chiral-symmetric
			{AIII} class at strong disorder},\ }\href
	{https://doi.org/10.1103/PhysRevLett.113.046802} {\bibfield  {journal}
		{\bibinfo  {journal} {Physical Review Letters}\ }\textbf {\bibinfo {volume}
			{113}},\ \bibinfo {pages} {046802} (\bibinfo {year} {2014})}\BibitemShut
	{NoStop}%
	\bibitem [{\citenamefont {Sykes}\ and\ \citenamefont
		{Barnett}(2021)}]{sykes_local_2021}%
	\BibitemOpen
	\bibfield  {author} {\bibinfo {author} {\bibfnamefont {J.}~\bibnamefont
			{Sykes}}\ and\ \bibinfo {author} {\bibfnamefont {R.}~\bibnamefont
			{Barnett}},\ }\bibfield  {title} {\bibinfo {title} {Local topological markers
			in odd dimensions},\ }\href {https://doi.org/10.1103/PhysRevB.103.155134}
	{\bibfield  {journal} {\bibinfo  {journal} {Physical Review B}\ }\textbf
		{\bibinfo {volume} {103}},\ \bibinfo {pages} {155134} (\bibinfo {year}
		{2021})}\BibitemShut {NoStop}%
	\bibitem [{\citenamefont {Loring}(2015)}]{loring_theory_2015}%
	\BibitemOpen
	\bibfield  {author} {\bibinfo {author} {\bibfnamefont {T.~A.}\ \bibnamefont
			{Loring}},\ }\bibfield  {title} {\bibinfo {title} {K -theory and
			pseudospectra for topological insulators},\ }\href
	{https://doi.org/10.1016/j.aop.2015.02.031} {\bibfield  {journal} {\bibinfo
			{journal} {Annals of Physics}\ }\textbf {\bibinfo {volume} {356}},\ \bibinfo
		{pages} {383} (\bibinfo {year} {2015})}\BibitemShut {NoStop}%
	\bibitem [{\citenamefont {Cerjan}\ and\ \citenamefont
		{Loring}(2022)}]{cerjan_local_2022}%
	\BibitemOpen
	\bibfield  {author} {\bibinfo {author} {\bibfnamefont {A.}~\bibnamefont
			{Cerjan}}\ and\ \bibinfo {author} {\bibfnamefont {T.~A.}\ \bibnamefont
			{Loring}},\ }\bibfield  {title} {\bibinfo {title} {Local invariants identify
			topology in metals and gapless systems},\ }\href
	{https://doi.org/10.1103/PhysRevB.106.064109} {\bibfield  {journal} {\bibinfo
			{journal} {Physical Review B}\ }\textbf {\bibinfo {volume} {106}},\ \bibinfo
		{pages} {064109} (\bibinfo {year} {2022})}\BibitemShut {NoStop}%
	\bibitem [{\citenamefont {Cerjan}\ and\ \citenamefont
		{Loring}(2024)}]{cerjan_classifying_2024}%
	\BibitemOpen
	\bibfield  {author} {\bibinfo {author} {\bibfnamefont {A.}~\bibnamefont
			{Cerjan}}\ and\ \bibinfo {author} {\bibfnamefont {T.~A.}\ \bibnamefont
			{Loring}},\ }\bibfield  {title} {\bibinfo {title} {Classifying photonic
			topology using the spectral localizer and numerical {{K-theory}}},\ }\href
	{https://doi.org/10.1063/5.0239018} {\bibfield  {journal} {\bibinfo
			{journal} {APL Photonics}\ }\textbf {\bibinfo {volume} {9}},\ \bibinfo
		{pages} {111102} (\bibinfo {year} {2024})}\BibitemShut {NoStop}%
	\bibitem [{\citenamefont {{Rodriguez-Vega}}\ \emph {et~al.}(2025)\citenamefont
		{{Rodriguez-Vega}}, \citenamefont {Loring},\ and\ \citenamefont
		{Cerjan}}]{rodriguez-vega_dimensional_2025}%
	\BibitemOpen
	\bibfield  {author} {\bibinfo {author} {\bibfnamefont {M.}~\bibnamefont
			{{Rodriguez-Vega}}}, \bibinfo {author} {\bibfnamefont {T.~A.}\ \bibnamefont
			{Loring}},\ and\ \bibinfo {author} {\bibfnamefont {A.}~\bibnamefont
			{Cerjan}},\ }\bibfield  {title} {\bibinfo {title} {Dimensional crossover of
			class {{D}} real-space topological invariants},\ }\href
	{https://doi.org/10.1038/s42005-025-02382-w} {\bibfield  {journal} {\bibinfo
			{journal} {Communications Physics}\ }\textbf {\bibinfo {volume} {8}},\
		\bibinfo {pages} {480} (\bibinfo {year} {2025})}\BibitemShut {NoStop}%
	\bibitem [{\citenamefont {Kreisel}\ \emph {et~al.}(2021)\citenamefont
		{Kreisel}, \citenamefont {Hyart},\ and\ \citenamefont
		{Rosenow}}]{kreisel_tunable_2021}%
	\BibitemOpen
	\bibfield  {author} {\bibinfo {author} {\bibfnamefont {A.}~\bibnamefont
			{Kreisel}}, \bibinfo {author} {\bibfnamefont {T.}~\bibnamefont {Hyart}},\
		and\ \bibinfo {author} {\bibfnamefont {B.}~\bibnamefont {Rosenow}},\
	}\bibfield  {title} {\bibinfo {title} {Tunable topological states hosted by
			unconventional superconductors with adatoms},\ }\href
	{https://doi.org/10.1103/PhysRevResearch.3.033049} {\bibfield  {journal}
		{\bibinfo  {journal} {Physical Review Research}\ }\textbf {\bibinfo {volume}
			{3}},\ \bibinfo {pages} {033049} (\bibinfo {year} {2021})}\BibitemShut
	{NoStop}%
	\bibitem [{\citenamefont {Kim}\ \emph {et~al.}(2014)\citenamefont {Kim},
		\citenamefont {Cheng}, \citenamefont {Bauer}, \citenamefont {Lutchyn},\ and\
		\citenamefont {Das~Sarma}}]{kim_helical_2014}%
	\BibitemOpen
	\bibfield  {author} {\bibinfo {author} {\bibfnamefont {Y.}~\bibnamefont
			{Kim}}, \bibinfo {author} {\bibfnamefont {M.}~\bibnamefont {Cheng}}, \bibinfo
		{author} {\bibfnamefont {B.}~\bibnamefont {Bauer}}, \bibinfo {author}
		{\bibfnamefont {R.~M.}\ \bibnamefont {Lutchyn}},\ and\ \bibinfo {author}
		{\bibfnamefont {S.}~\bibnamefont {Das~Sarma}},\ }\bibfield  {title} {\bibinfo
		{title} {Helical order in one-dimensional magnetic atom chains and possible
			emergence of {{Majorana}} bound states},\ }\href
	{https://doi.org/10.1103/PhysRevB.90.060401} {\bibfield  {journal} {\bibinfo
			{journal} {Physical Review B}\ }\textbf {\bibinfo {volume} {90}},\ \bibinfo
		{pages} {060401} (\bibinfo {year} {2014})}\BibitemShut {NoStop}%
	\bibitem [{\citenamefont {Ma{\'s}ka}\ \emph {et~al.}(2021)\citenamefont
		{Ma{\'s}ka}, \citenamefont {Sedlmayr}, \citenamefont {Kobia{\l}ka},\ and\
		\citenamefont {Doma{\'n}ski}}]{maska_unconventional_2021}%
	\BibitemOpen
	\bibfield  {author} {\bibinfo {author} {\bibfnamefont {M.~M.}\ \bibnamefont
			{Ma{\'s}ka}}, \bibinfo {author} {\bibfnamefont {N.}~\bibnamefont {Sedlmayr}},
		\bibinfo {author} {\bibfnamefont {A.}~\bibnamefont {Kobia{\l}ka}},\ and\
		\bibinfo {author} {\bibfnamefont {T.}~\bibnamefont {Doma{\'n}ski}},\
	}\bibfield  {title} {\bibinfo {title} {Unconventional topological transitions
			in a self-organized magnetic ladder},\ }\href
	{https://doi.org/10.1103/PhysRevB.103.235419} {\bibfield  {journal} {\bibinfo
			{journal} {Physical Review B}\ }\textbf {\bibinfo {volume} {103}},\ \bibinfo
		{pages} {235419} (\bibinfo {year} {2021})}\BibitemShut {NoStop}%
	\bibitem [{\citenamefont {Braunecker}\ \emph {et~al.}(2010)\citenamefont
		{Braunecker}, \citenamefont {Japaridze}, \citenamefont {Klinovaja},\ and\
		\citenamefont {Loss}}]{braunecker_spinselective_2010}%
	\BibitemOpen
	\bibfield  {author} {\bibinfo {author} {\bibfnamefont {B.}~\bibnamefont
			{Braunecker}}, \bibinfo {author} {\bibfnamefont {G.~I.}\ \bibnamefont
			{Japaridze}}, \bibinfo {author} {\bibfnamefont {J.}~\bibnamefont
			{Klinovaja}},\ and\ \bibinfo {author} {\bibfnamefont {D.}~\bibnamefont
			{Loss}},\ }\bibfield  {title} {\bibinfo {title} {Spin-selective {{Peierls}}
			transition in interacting one-dimensional conductors with spin-orbit
			interaction},\ }\href {https://doi.org/10.1103/PhysRevB.82.045127} {\bibfield
		{journal} {\bibinfo  {journal} {Physical Review B}\ }\textbf {\bibinfo
			{volume} {82}},\ \bibinfo {pages} {045127} (\bibinfo {year}
		{2010})}\BibitemShut {NoStop}%
	\bibitem [{\citenamefont {Chiu}\ \emph {et~al.}(2016)\citenamefont {Chiu},
		\citenamefont {Teo}, \citenamefont {Schnyder},\ and\ \citenamefont
		{Ryu}}]{chiu_classification_2016}%
	\BibitemOpen
	\bibfield  {author} {\bibinfo {author} {\bibfnamefont {C.-K.}\ \bibnamefont
			{Chiu}}, \bibinfo {author} {\bibfnamefont {J.~C.~Y.}\ \bibnamefont {Teo}},
		\bibinfo {author} {\bibfnamefont {A.~P.}\ \bibnamefont {Schnyder}},\ and\
		\bibinfo {author} {\bibfnamefont {S.}~\bibnamefont {Ryu}},\ }\bibfield
	{title} {\bibinfo {title} {Classification of topological quantum matter with
			symmetries},\ }\href {https://doi.org/10.1103/RevModPhys.88.035005}
	{\bibfield  {journal} {\bibinfo  {journal} {Reviews of Modern Physics}\
		}\textbf {\bibinfo {volume} {88}},\ \bibinfo {pages} {035005} (\bibinfo
		{year} {2016})}\BibitemShut {NoStop}%
	\bibitem [{\citenamefont {Hughes}\ \emph {et~al.}(2011)\citenamefont {Hughes},
		\citenamefont {Prodan},\ and\ \citenamefont
		{Bernevig}}]{hughes_inversionsymmetric_2011}%
	\BibitemOpen
	\bibfield  {author} {\bibinfo {author} {\bibfnamefont {T.~L.}\ \bibnamefont
			{Hughes}}, \bibinfo {author} {\bibfnamefont {E.}~\bibnamefont {Prodan}},\
		and\ \bibinfo {author} {\bibfnamefont {B.~A.}\ \bibnamefont {Bernevig}},\
	}\bibfield  {title} {\bibinfo {title} {Inversion-symmetric topological
			insulators},\ }\href {https://doi.org/10.1103/PhysRevB.83.245132} {\bibfield
		{journal} {\bibinfo  {journal} {Physical Review B}\ }\textbf {\bibinfo
			{volume} {83}},\ \bibinfo {pages} {245132} (\bibinfo {year}
		{2011})}\BibitemShut {NoStop}%
	\bibitem [{\citenamefont {P{\"o}yh{\"o}nen}\ \emph {et~al.}(2014)\citenamefont
		{P{\"o}yh{\"o}nen}, \citenamefont {Weststr{\"o}m}, \citenamefont
		{R{\"o}ntynen},\ and\ \citenamefont {Ojanen}}]{poyhonen_majorana_2014}%
	\BibitemOpen
	\bibfield  {author} {\bibinfo {author} {\bibfnamefont {K.}~\bibnamefont
			{P{\"o}yh{\"o}nen}}, \bibinfo {author} {\bibfnamefont {A.}~\bibnamefont
			{Weststr{\"o}m}}, \bibinfo {author} {\bibfnamefont {J.}~\bibnamefont
			{R{\"o}ntynen}},\ and\ \bibinfo {author} {\bibfnamefont {T.}~\bibnamefont
			{Ojanen}},\ }\bibfield  {title} {\bibinfo {title} {Majorana states in helical
			{{Shiba}} chains and ladders},\ }\href
	{https://doi.org/10.1103/PhysRevB.89.115109} {\bibfield  {journal} {\bibinfo
			{journal} {Physical Review B}\ }\textbf {\bibinfo {volume} {89}},\ \bibinfo
		{pages} {115109} (\bibinfo {year} {2014})}\BibitemShut {NoStop}%
	\bibitem [{\citenamefont {Choi}(1988)}]{choi_almost_1988}%
	\BibitemOpen
	\bibfield  {author} {\bibinfo {author} {\bibfnamefont {M.~D.}\ \bibnamefont
			{Choi}},\ }\bibfield  {title} {\bibinfo {title} {Almost commuting matrices
			need not be nearly commuting},\ }\href
	{https://doi.org/10.1090/S0002-9939-1988-0928973-3} {\bibfield  {journal}
		{\bibinfo  {journal} {Proceedings of the American Mathematical Society}\
		}\textbf {\bibinfo {volume} {102}},\ \bibinfo {pages} {529} (\bibinfo {year}
		{1988})}\BibitemShut {NoStop}%
\end{thebibliography}

%

\end{document}